# Extreme Ultraviolet Time-Domain Brillouin Scattering Enhanced by Intrinsic Nanostructuring

Anya Grafov[†,1], Emma E. Nelson[†,1], Brendan McBennett*[,2], Na Li**[,1], Sinéad Ryan[1], Albert Beardo[3], Ethan Berk[1], Jiayi Liu[1], Yunhao Li[1], Sundar Kunwar[4], Justin M. Shaw[2], Aiping Chen[4], Sadegh Yazdi[5], Henry C. Kapteyn[1,6], Margaret M. Murnane[1], and Joshua L. Knobloch[7]

[1]Department of Physics, JILA, and STROBE NSF Science and Technology Center, University of Colorado and NIST, Boulder, Colorado 80309 USA

[2]Applied Physics Division, National Institute of Standards and Technology, Boulder, Colorado 80305, USA

[3]Department of Physics, Universitat Autònoma de Barcelona, 08193 Bellaterra, Catalonia, Spain

[4]Center for Integrated Nanotechnologies, Los Alamos National Laboratory, Los Alamos, New Mexico 87545

[5]Renewable and Sustainable Energy Institute and the Materials Science & Engineering Program, University of Colorado, Boulder, Colorado 80309 USA

[6]KMLabs Inc., 4775 Walnut St. #102, Boulder, Colorado 80309 USA

[7]Department of Physics, Utah State University, Logan, Utah 84322 USA

†co-first authors

*brendan.mcbennett@nist.gov

**na.li-1@colorado.edu

## Abstract:

Time-domain Brillouin scattering using visible lasers allows for rapid and nondestructive characterization of subsurface material properties, with wide-ranging applications in semiconductor metrology, biological imaging, and materials science. Extending time-domain Brillouin scattering to the extreme ultraviolet (EUV) regime is attractive because the shorter wavelengths and elemental selectivity can provide a more sensitive probe at sub-100nm length scales. However, in many materials, EUV time-domain Brillouin scattering is limited by the short absorption length of the EUV light. In this work, we demonstrate time-domain Brillouin scattering using a tabletop EUV source, by impulsively exciting longitudinal acoustic pulses in a thin vanadium dioxide ($VO_2$) film, and monitoring the change in reflectivity of an ultrafast, multi-wavelength EUV probe derived from high harmonic generation. We observe Brillouin oscillations with the expected dependence on EUV wavelength and incidence angle, but with a surprisingly large amplitude and long lifetime, despite the short EUV absorption length in $VO_2$. Using numerical simulations, we show that this can be attributed to the intrinsically nanostructured surface topography of the $VO_2$ film, which has feature sizes comparable to the EUV wavelength. These results highlight how time-domain Brillouin scattering can be extended beyond visible probes and optically transparent media using a tabletop EUV laser source, allowing for the characterization of opaque materials, and complements a growing body of work which shows how surface roughness and nanostructuring can be exploited to enhance dynamic EUV metrology.

## Introduction:

Knowledge of subsurface material properties is crucial for the design of faster and more energy-efficient nano, energy, and quantum devices. Many traditional metrology techniques are used to characterize subsurface properties, including material thickness, porosity, stiffness, the presence of defects, layer composition, and interface quality. Though widely used, many of these techniques have significant limitations. Transmission electron microscopy requires destructive sample preparation, including cutting and coating [1], [2]. Techniques such as atomic force microscopy (AFM) [3] and scanning probe microscopy [4], [5] are only sensitive to surface properties, while Raman spectroscopy [6], [7] lacks sufficient spatial resolution for nanoscale geometries. Pulsed laser techniques offer a precise, non-destructive alternative for the structural and elastic property characterization of nanoscale materials. This is well-demonstrated by picosecond ultrasonics, an ultrafast technique that launches an acoustic pulse in a material and monitors the resulting changes in the dielectric constant [8], [9]. Related acoustic techniques that use structured illumination [10], [11], [12], [13] or nanograting transducers to launch surface acoustic waves [14], [15] are also highly effective at characterizing nanoscale material properties.

Brillouin scattering—the inelastic interaction between photons and acoustic waves—can be utilized in both time- and frequency-domain experiments to probe subsurface material properties. Frequency-domain Brillouin scattering measures the frequency shift of a laser interacting with acoustic waves to extract specific structural and mechanical properties [16], [17], [18] . In contrast, time-domain Brillouin scattering (TDBS) utilizes an optical pump-probe approach; a pump laser generates a longitudinal acoustic pulse, and a time-delayed probe laser reflects off the acoustic pulse as it propagates through the depth of the material [19], [20], [21], [22]. In transparent materials, monitoring the velocity of this acoustic pulse provides depth-resolved profiles of subsurface elastic and structural properties. However, because these experiments are typically performed with visible lasers, their capabilities are fundamentally limited. Visible light restricts the accessible wavevector range in frequency-domain measurements, while TDBS experiments require transducer layers to effectively launch short acoustic pulses into otherwise transparent media [23].

To overcome these limitations, short wavelength extreme ultraviolet (EUV) light can be used for time-domain Brillouin scattering (EUV-TDBS). Using EUV light as a probe offers several distinct advantages over visible sources, including inherent elemental specificity and the ability to access nanometer length scales. Furthermore, EUV pulses created using tabletop high-harmonic generation (HHG) possess ultrashort pulse durations and multiple wavelengths, as HHG naturally produces a femtosecond, broad bandwidth spectrum with discrete harmonic peaks. These characteristics allow for the probing of femtosecond dynamics and for simultaneous measurements across multiple EUV wavelengths. Despite these advantages, Brillouin scattering with EUV light remains challenging due to the lack of high-resolution spectrometers for frequency-domain measurements, small photoelastic constants, and short attenuation lengths [24]. For these reasons, EUV-TDBS has only been demonstrated once at a facility-scale EUV source to measure acoustic pulses in $\beta$-$Ga_2O_3$ [25]. Separately, Capotondi et al. [26] used EUV diffuse scattering to characterize surface phonons across a range of wavelengths, enhancing the measurement sensitivity by exploiting the interference with EUV light scattered from the natural surface roughness of the materials studied.

Vanadium dioxide ($VO_2$) is of significant interest for various applications due to its ultrafast and highly accessible insulator-to-metal phase transition (IMT) near 340 K [27]. One potential application for $VO_2$ is in high-speed optical switching [28]; multiple studies have shown that the IMT occurs on timescales less than 200 fs [29], [30], with some evidence suggesting that the initial dynamics occur in tens of femtoseconds [31], [32], [33]. The IMT can be triggered multiple ways, including optically via an ultrafast laser pulse; however, the exact mechanisms driving the phase transition are still not fully understood [34], [35], [36], [37], [38]. Other applications for $VO_2$ include optical storage [39], [40], optical metamaterials [41], and ultrafast laser optics [42], [43]. On the macroscale, $VO_2$ coatings have also been used in smart windows [44].

In this work, we demonstrate tabletop EUV-TDBS in a $VO_2$ thin film, using an HHG-derived EUV source to probe an acoustic pulse launched by a near-infrared pump pulse. Although $VO_2$ strongly absorbs the EUV probe, the nanostructured topography of this sample allows for the detection and characterization of a propagating acoustic pulse in a highly nonuniform nanostructured environment. We observe oscillations in the time-resolved EUV reflectivity that shift to higher frequencies with increasing photon energy and decreasing incidence angle, consistent with the dispersion expected for Brillouin scattering [22]. To validate our experimental data, we model the shift in Brillouin frequency for a flat, uniform $VO_2$ film with both an analytical expression and a numerical simulation. These models successfully reproduce the trend of increasing frequency with increasing EUV photon energy. By incorporating nanostructuring into the simulated $VO_2$ film, we qualitatively capture multiple key aspects of our experimental data, including the chirped frequencies and the extended durations of the oscillations. Together, these results demonstrate tabletop EUV time-domain Brillouin scattering, expanding the techniques available for non-destructive characterization of elastic properties in nanoscale materials.

## EUV-TDBS to Characterize a $VO_2$ Thin Film

The $VO_2$ film measured in this work was fabricated by pulsed laser deposition on a c-axis sapphire substrate. Atomic force microscopy (AFM) and cross-sectional scanning transmission electron microscopy (STEM) measurements reveal that the surface profile consists of irregular, rounded nanostructures, as depicted in the schematic in Figure 1A, and in the STEM image in Figure 1B. These nanoscale structures, referred to hereafter as features, are not deliberately fabricated or patterned; they form naturally during deposition and are an intrinsic, well-documented characteristic of $VO_2$ films [45], [46]. In the section of our sample measured with AFM, the feature heights vary from 30 nm to 80 nm, with outliers reaching up to around 100 nm. The STEM image (Figure 1B) confirms that while the top surface is complex due to the nanoscale features, the $VO_2$ film maintains a sharp and flat interface with the sapphire substrate. Further details on the sample fabrication and characterization are provided in the Methods section and in SI Section S1.

Transient reflectivity measurements of the $VO_2$ film were performed at the X-MATTER beamline [47]. While this tabletop EUV experiment has previously been utilized to characterize a magnetic phase transition [48], and to measure transient reflectivity in metallic thin films [47], this work represents the first application of the beamline to probe subsurface acoustic properties via TDBS. The experiment utilizes a pump-probe geometry (Figure 1A); the output of a 5 kHz Ti:Sapphire amplifier is split into near-infrared pump pulses that impulsively excite the $VO_2$ film, and time-delayed EUV probe pulses. The EUV probe consists of broad bandwidth spectrum with discrete photon energies spanning approximately 26 eV to 47 eV. After reflecting from the excited area of the $VO_2$ film, the EUV probe pulses are spectrally dispersed onto a CCD detector, allowing for the simultaneous recording of the transient reflectivity across multiple probe photon energies.

As shown in Figure 1C, the transient EUV reflectivity measurements at two different incidence angles (50.75° and 55.5°) reveal pronounced oscillations following excitation by the pump pulse. The oscillation frequencies depend on the EUV probe wavelength and incidence angle, as expected for TDBS. While traditional TDBS relies on optically transparent media to allow the probe to penetrate the material and reflect off the propagating acoustic waves, EUV light is highly absorbed by $VO_2$. However, as we demonstrate in the following sections, the nanostructured surface enables the detection of Brillouin oscillations and the extraction of subsurface acoustic properties despite the strong opacity of the film.

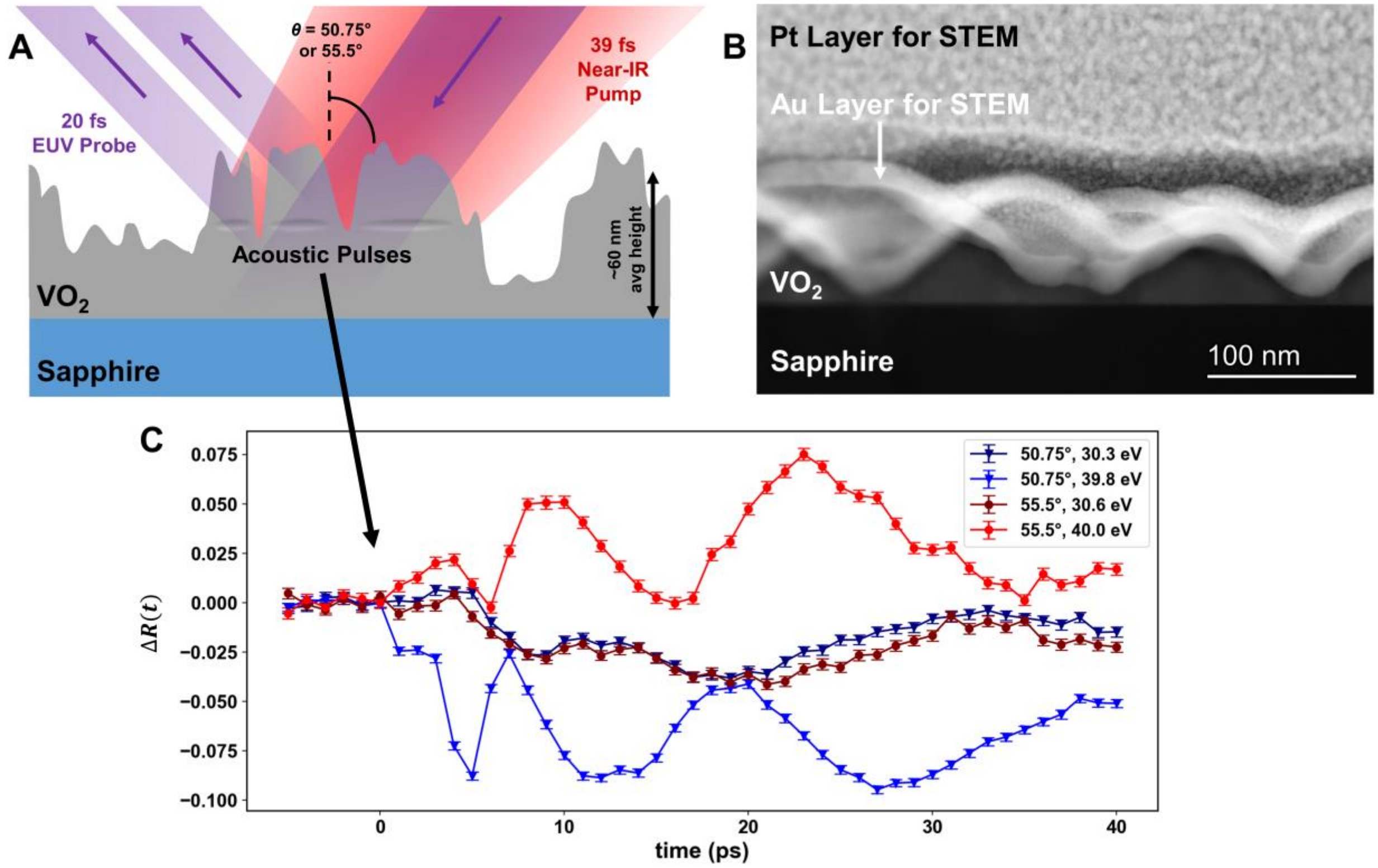

**Figure 1 – $VO_2$ thin film and TDBS experiment. (A)** Schematic of the $VO_2$ thin film on a sapphire substrate with the pump and probe beams incident on the sample surface. The 39 fs near-infrared pump pulse is shown in red, and the 20 fs EUV probe beam is shown in purple. Data was taken at two angles: 50.75° and 55.5° with respect to normal. The infrared pump generates an acoustic pulse in the $VO_2$ film, shown by the gray gradient in the film. The EUV probe reflects from the surface of the $VO_2$, the sapphire interface, and the acoustic pulse, producing time-varying interference which gives rise to the oscillations shown in the experimental data. The film is about 60 nm thick on average and up to 100 nm thick in its tallest sections**. (B)** Scanning transmission electron microscope (STEM) image of a cross section of the sample. The darkest gray is the sapphire substrate, and the middle gray is the $VO_2$ film. The white banding and the light gray on top of it are the Au layer and the Pt layer, respectively. These layers were deposited to protect the film before STEM. **(C)** Experimental data taken at two angles of incidence. The triangular points in blue were taken at a pump and probe angle of 50.75°. The circular points in red were taken at an angle of 55.5°. For both angles, the brighter data traces were taken with probe energies of approximately 40 eV, and the darker ones were taken at approximately 30.5 eV.

## EUV-TDBS Results and Experimental Data Analysis

Figure 1C shows the transient EUV reflectivity $\Delta R(t)$ for probe incidence angles of 50.75° (blue triangles, 30.3 eV and 39.8 eV harmonics) and 55.5° (red circles, 30.6 eV and 40.0 eV harmonics). The transient reflectivity data exhibit strong oscillations which emerge approximately 9 ps after laser excitation and persist throughout the 40 ps measurement window. The oscillations disappear rapidly after approximately 40 ps, as shown in Supplementary Information Section 2.1, which also contains full datasets for the remaining harmonic energies. Crucially, the frequency of the oscillations depends strongly on EUV photon energies. In general, the oscillation amplitude is stronger for energies above the vanadium $M_{2,3}$ edge at approximately 39 eV[31], [49]; however, a quantitative analysis of the energy-dependent resonance response is beyond the scope of this work, which focuses instead on the frequency dispersion of the Brillouin oscillations. The oscillations at the higher on-resonance photon energies also display a significant negative chirp, where the oscillation frequency decreases significantly for larger delay times (see Figure 2). For the data shown in Figure 1C, the sample is at room temperature before the arrival of the infrared pump pulse. When the sample is instead heated and held above the phase transition temperature during measurement, as shown in Supplementary Information section S2.1, the observed behavior is qualitatively similar to the room temperature behavior, indicating that the phase transition is not primarily responsible for the strength of the Brillouin oscillations.

To extract the dominant oscillation frequencies from the measured $\Delta R(t)$ data, we apply a continuous wavelet transform (CWT) in MATLAB [50], [51] to the transient reflectivity for each harmonic energy. A CWT allows for the characterization of oscillation frequency even in the presence of strong chirp, which limits the use of other frequency analysis techniques. In Figure 2A, we plot the CWT amplitude for the 50.75° experimental data for eight probe energies. As seen in the transient reflectivity data, the acoustic pulse is generated in the first 9 ps following excitation by the pump, so distinct oscillation frequencies are not present during this period. Furthermore, because CWT analysis is susceptible to boundary artifacts, results at the edges of the measurement time window are less accurate—these are shown as gray shaded regions in Figure 2A. To account for the formation of the initial acoustic pulse and these edge effects, we exclude the first 15 ps of data when determining the peak frequency.

The black points in Figure 2A indicate the strongest frequency extracted from the valid region of each dataset. We observe that the dominant oscillation frequency increases as the harmonic energy increases. Examples of the extracted frequency plotted against the data at specific harmonic energies are shown in Figure 2B, where the horizontal axis is the time delay, with the zero re-defined as the time where the strongest frequencies appear in Figure 2A (black dots). Figure 2B highlights not only the strong chirp of the on-resonance harmonics in our EUV-TDBS experiment, but also how well the extracted frequencies fit the experimental oscillations despite the presence of chirp. The extracted oscillation frequencies as a function of probe photon energy for the room-temperature datasets at both incidence angles are shown in Figure 2C as triangles and circles, respectively. Figure 2C clearly shows a key experimental result; the extracted oscillation frequency increases with EUV photon energy for both probe incidence angles. The CWTs and extracted frequencies of the full datasets are provided in the Supplementary Information Section S2.2. The 46.4 eV harmonic in the 55.5° data set and the 27.3 eV harmonic in the 50.75° data set were excluded from the dispersion plot as no clear Brillouin frequency was observed (see Supplementary Information Section S2.2).

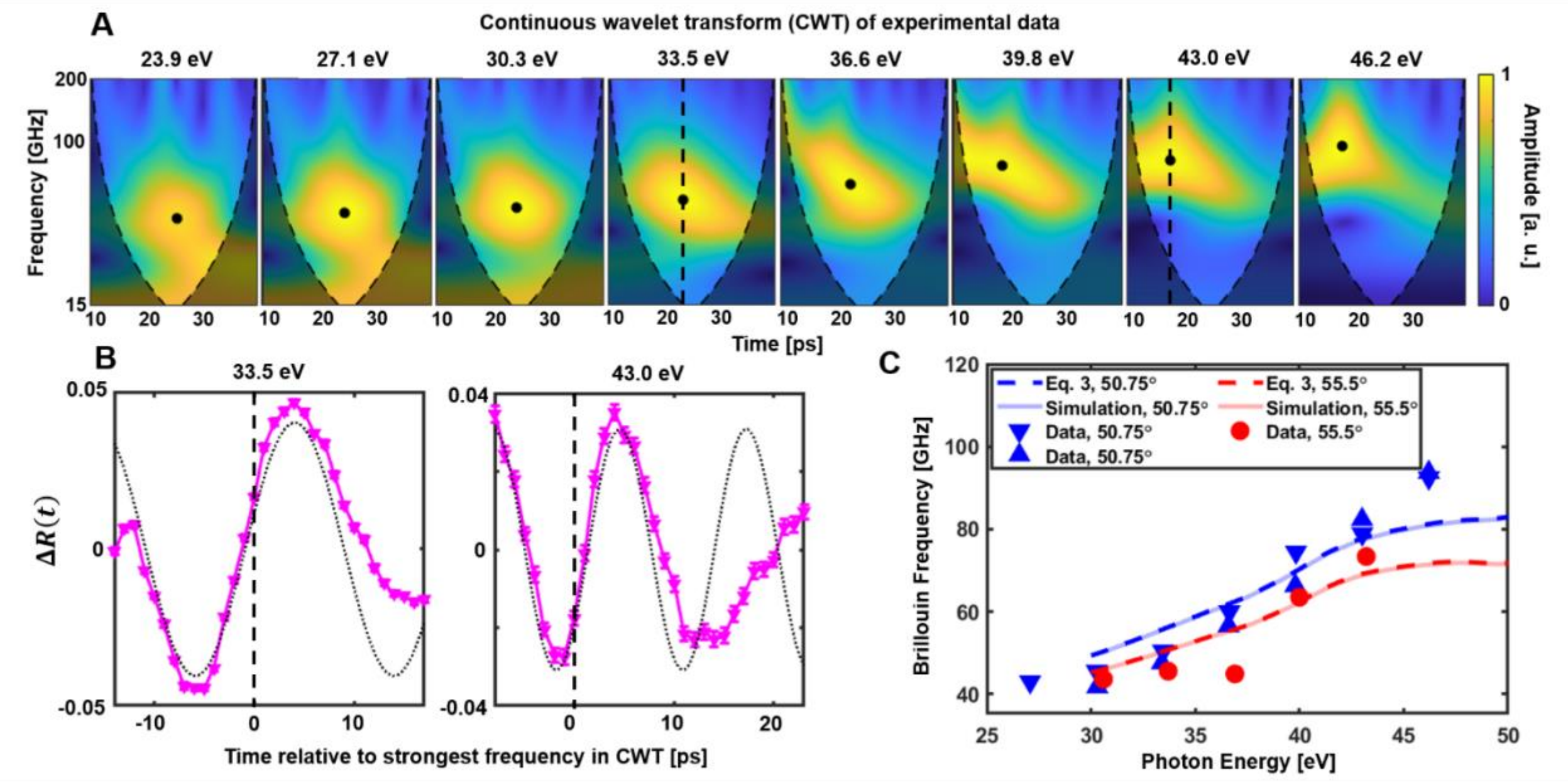

**Figure 2: Analysis of EUV transient reflectivity data. (A)** The amplitude of the CWT of the EUV transient reflectivity data at an angle of incidence of 50.75° for eight harmonic energies. The strongest frequency in the central region of the transform is shown as a black dot, which tends to higher frequencies as EUV energy increases. Gray areas indicate boundary effects in the transform. **(B)** Raw EUV transient reflectivity for selected energies (magenta triangles) plotted with the extracted strongest frequency from the continuous wavelet transform (black dashed). The mean of the data is set to zero, and the time axis represents the delay time relative to the occurrence of the maximal frequency. **(C)** The frequency of the Brillouin oscillations in the transient reflectivity data (triangles, circles) as a function of the EUV harmonic energy compared against Eq. 3 (dashed) and numerical simulations (solid) for a flat, uniform $VO_2$ film. The two incidence angles 50.75° and 55.5° are shown as blue and red, respectively.

## Brillouin Oscillation Frequency in Absorbing Materials

To qualitatively model the experimentally observed increase in Brillouin frequency as a function of EUV photon energy, as shown by the circles and triangles in Figure 2C, we must first derive an expression for the Brillouin frequency in opaque media. The Brillouin frequency in transparent media is $f_B = \left(\frac{2v}{\lambda}\right)\sqrt{n^2 - \sin^2\theta}$ [22], where $\lambda$ is the vacuum wavelength, $\theta$ is the incidence angle from normal, $n$ is the refractive index, and $v$ is the longitudinal acoustic velocity. To derive the Brillouin frequency in absorbing (opaque) media, we define $n$ as the complex index of refraction where $n = 1 - \delta + i\beta$. However, in the equation above for $f_B$ in transparent media, there is no absorption, so $n$ is real. In the EUV-TDBS experiment, the EUV probe is absorbed rapidly by the $VO_2$ film, with an average penetration depth of < 10 nm between 30 eV and 50 eV at our incidence angles [24]. Therefore, we must consider the inhomogeneous plane wave,

$$\vec{E}'(x, z, t) = E_0' \exp[ik_x' x + i\mathrm{Re}[k_z']z - \mathrm{Im}[k_z']z - i\omega t], \tag{1}$$

which results from the transmission of a plane wave with wavevector $\vec{k} = (k_x, k_z)$ incident from vacuum on the interface at $z = 0$ [52]. The electromagnetic boundary conditions at the interface dictate that $k_x' = k_x$, such that

$$k_z' = \sqrt{(1 - \delta + i\beta)^2 k^2 - k_x^2}, \tag{2}$$

where $n = 1 - \delta + i\beta$ in an absorbing medium, and $k = |\vec{k}|$. The angle of refraction and wavelength of the wavelike component of Eq. 1 can be calculated as $\tan \theta' = k_x/\mathrm{Re}[k_z']$ and $\lambda' = 2\pi/\sqrt{k_x^2 + \mathrm{Re}[k_z']^2}$, respectively, such that the Brillouin frequency can be expressed as:

$$f_B = \frac{v}{\pi} Re[k_z'] = \frac{2v}{\lambda} Re\left[\sqrt{n^2 - \sin^2 \theta}\right]. \tag{3}$$

Figure 2C compares the Brillouin frequency predicted using Eq. 3 in a uniform film of $VO_2$ to the experimental data on the nanostructured $VO_2$ film at the two experimental incidence angles, with $k_z'$ calculated from tabulated refractive indices [24] and $v = 2263$ m/s, which was fit to the experimental dispersion, as shown by the dashed lines in Figure 1C. The increasing trend in Brillouin frequency predicted by Eq. 3 agrees with the experimental data for all except the highest photon energy. We note that the predictions from Eq. 3 do not extend below 30 eV because the literature does not quote refractive indices for $VO_2$ at these values [24]. The fitted acoustic velocity is lower than the bulk value for $VO_2$ of >4000 m/s [53], [54], but is comparable to previous measurements of polycrystalline thin films (see Discussion) [55], [56].

## Numerical Simulation of EUV-TDBS in $VO_2$ Films

Surprisingly, despite the strong EUV absorption in the $VO_2$ film, the Brillouin oscillations in the on-resonance harmonic signals are strong and chirped, and do not decay throughout the measured 40 ps time window. Furthermore, the simple analytical equation (Eq. 3) derived in the previous section successfully reproduces the trend of increasing frequency with increasing photon energy but does not capture the changing amplitude or the chirp of the signal.

To qualitatively explain these behaviors, we develop a simplified numerical model of the $VO_2$ film measured in the EUV-TDBS experiment. The complex surface topography of the $VO_2$ sample, as revealed by AFM and STEM measurements (see Supplementary Information Section S1.1 and in Figure 1B), is difficult to model quantitatively. Therefore, we approximate the sample as a series of periodic pillars of $VO_2$ on top of a uniform $VO_2$ thin film on a sapphire substrate, as shown in Figure 3A. This geometry allows for the qualitative examination of different parameters (discussed in SI Section S3.4), including the pillar duty cycle, period, and height, which affect the oscillation frequency, amplitude and chirp, without being too computationally expensive or over-modeling the sample.

We set the period of the pillars ($P$) to 140 nm to match the average feature size extracted from AFM measurements; while an exact representation of the sample would require a superposition of various pillar sizes and periods, this average period successfully approximates the surface profile of this $VO_2$ film (for AFM measurements and analysis see Supplementary Information Section S1.1). The linewidth of the pillars ($L$) is varied such that the duty cycle ($\eta = L / P$) runs between $\eta = 1$ (a uniform film) and $\eta = 0.2$. The height of the pillars is set to 90 nm, which is near the upper end of the estimated physical sample thickness from AFM and STEM. We use this film thickness because the fitted velocity of 2263 m/s and the persistence of the oscillations until 40 ps in the experimental data require a >80 nm film, even though this value is larger than the average measured AFM feature height (see Discussion for more details).

We model the acoustic wave with a ‘slab’ composed of two 10 nm layers of $VO_2$, one at 2% lower density than the rest of the material followed by another at 2% higher density than bulk $VO_2$, which is consistent with typical laser-excited acoustic pulse profiles [57], [58]. The acoustic wave is assumed to originate from the $VO_2$-substrate interface (the justification for this assumption is elaborated in the Discussion section and SI Section S3.3) and to propagate upward at a velocity of 2263 m/s. The thickness and density variation of the slab was chosen to both reproduce the approximate amplitude of the experimental data and to allow the pulse to be generated in the first 9 ps after laser excitation. The physical pulse width in the experiment is unknown but corresponds to consistent sharp features in the data, so we parametrize the simulated acoustic pulse to reproduce these features in the simulations (see SI Sections S3.1 and S3.2).

Using this simplified geometry, we implement rigorous coupled-wave analysis (RCWA) to simulate the change in EUV reflectivity due to the moving acoustic pulse. We utilize the validated RETICOLO package [59] in MATLAB [50] to perform these numerical calculations. The incidence angles and photon energies of the probe beam used in the simulations match those used in the experiment. Refractive indices of $VO_2$ and sapphire as a function of density are calculated from the Center for X-Ray Optics (CXRO) database [24], and these data are linearly extrapolated for the longest wavelengths not available in the literature (below 30 eV). RCWA computes the specularly reflected intensity as a function of the acoustic pulse position. To produce the simulated $\Delta R(t)$ shown in Figure 3C, the time-dependent intensity is normalized against the static reflectivity of the unpumped film, directly mirroring the transient reflectivity calculation applied to the experimental data (see Eq. 4 in the Methods section). See SI Section S3 for more details on the creation of the RCWA simulations and their implementation.

To validate our numerical simulations, we simulate EUV reflectivity $\Delta R(t)$ for the experimental wavelength range of a 100 nm thick, flat, uniform $VO_2$ film ($\eta = 1$) with a downward propagating acoustic wave. We extract the Brillouin frequency via the Matrix Pencil Method described in Ref. [60] and plot the results in Figure 2C. We find excellent agreement between the reflectivities from the numerical simulations and Eq. 3 applied to a uniform $VO_2$ thin film probed by EUV light. Both the simulations and the theory, shown in Figure 2C as solid and dashed lines respectively, reproduce the trend of increasing Brillouin frequency with increasing photon energy. However, for a uniform film, the oscillations decay within nearly a single temporal oscillation, as one would expect for a highly absorbing material, in contrast to the experimental data.

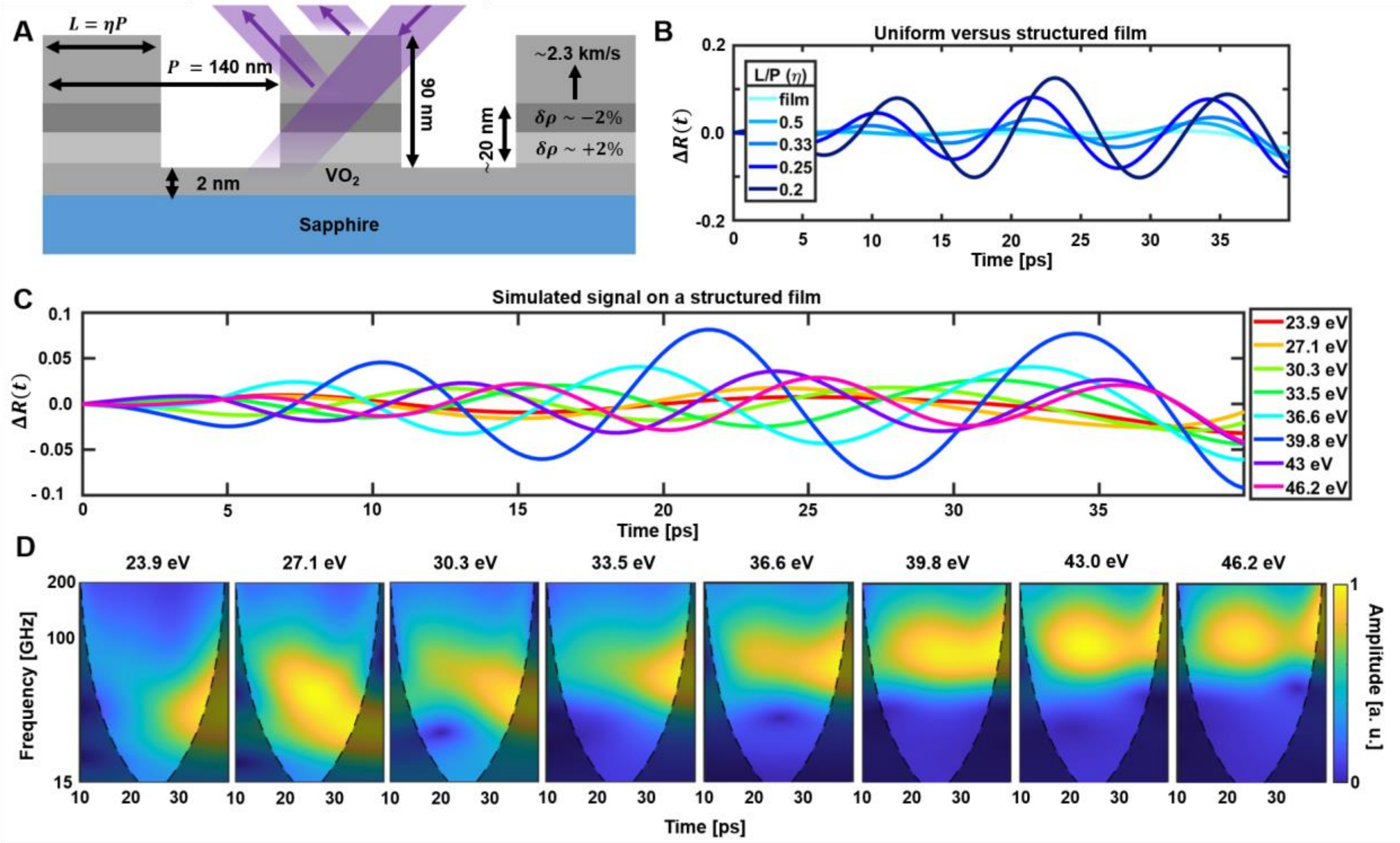

**Figure 3: Rigorous Coupled Wave Analysis Model of EUV Time-Resolved Brillouin Scattering. (A)** Numerical simulation geometry which is modeled as a rectangular grating of $VO_2$ on top of a thin film of $VO_2$ on a sapphire substrate to approximate the intrinsic nanostructuring of the physical sample. The acoustic pulse is approximated as a slab of lower and higher density (2%) that propagates upward through the structures at a constant velocity. **(B)** Transient reflectivity results for an EUV energy of 39.8 eV from the numerical model as a function of time after the acoustic pulse is launched from the film substrate interface. The multiple curves indicate different duty cycles (*L/P*) illustrating that smaller structuring allows for stronger and longer-lived EUV-TDBS signal. **(C)** Numerical transient reflectivity results for multiple EUV energies at a duty cycle of ¼. The first 9 ps correspond to the creation of the acoustic pulse, and the simulation is terminated when the pulse reaches the surface of the nanostructure. **(D)** The amplitude of the continuous wavelet transform of each harmonic energy simulation in part (C) with parameters identical to that performed on the experimental data in Figure 2. The frequency content increases as the harmonic energy increases, and the frequency decreases slightly for longer-time delays, both of which are in qualitative agreement with the experimental data.

We next consider the numerical simulation results for a structured $VO_2$ film with an upward propagating acoustic wave launched from the film-substrate interface (see Discussion and SI Section S3), as shown in Figure 3, using parameters described above. Figure 3B shows simulations at a photon energy of 38.9 eV at different values of the duty cycle $\eta$. As $\eta$ decreases (i.e. decreasing $VO_2$ pillar width at a constant period), the amplitude, duration, and chirp of the oscillations increase greatly, which is consistent with experimental observations. This indicates that the complex topography of the nanostructured $VO_2$ surface allows the photons to interact with the acoustic pulse further into the film, compared to the smooth, uniform film. Figure 3C show the simulated change in reflectivity $\Delta R(t)$ for eight photon energies—the same energies as in the experiment—for $\eta = 0.25$. Figure 3D plots the CWT amplitudes extracted in an identical fashion to those in Figure 2A for each of the simulated photon energies. We clearly see in Figure 3D that the simulations show an increase of the dominant oscillation frequency with increasing photon energy, which is indicative of TDBS. These frequencies also downshift with increasing incidence angle, which is consistent with both the experimental data and analytical results shown in Figure 2C. The CWTs of the numerical simulations show that the frequency content of the Brillouin oscillations shifts to lower frequencies for longer delay times (negative chirp) for a few of the intermediate harmonic energies. More details on the numerical simulations are included in the Supplementary Information Section S3.

## Discussion

The experimental $\Delta R(t)$ data for each EUV harmonic, shown in Figure 1C, display strong oscillations whose frequencies increase with the probe photon energy, a hallmark of Brillouin scattering. For harmonic energies between approximately 33 eV and 43 eV, these frequencies are reproduced by the analytical model for Brillouin scattering in an absorbing medium (Eq. 3), and our numerical simulations further qualitatively demonstrate this frequency dispersion. Furthermore, the experimental data exhibits a shift in the oscillation frequency when the probe incidence angle is varied. Together, these observations confirm that the strong modulations in the EUV probe $\Delta R(t)$ are Brillouin oscillations generated by a propagating acoustic pulse within the highly absorbing $VO_2$ film.

Despite the evidence supporting EUV-TDBS as the mechanism responsible for the oscillations in reflectivity, the experimental data exhibits several surprising characteristics—most notably, the large amplitude of the Brillouin oscillations (especially for on-resonance harmonics) and the low damping of these oscillations within the first 40 ps, despite the high absorption of $VO_2$. The simple numerical simulations shown in Figure 3B qualitatively demonstrate that a structured surface can amplify Brillouin oscillations and increase their lifetime in a highly absorbing material. However, other factors may also significantly contribute to this increase in the amplitude and lifetime of the signal. While the numerical simulations incorporate the changing refractive index as a function of photon energy, non-equilibrium effects induced by the ultrafast laser pump pulse and the modifications to the band structure due to the metal-to-insulator phase transition are not included, and could have a significant impact on the experimental signal for the full time window [31].

The Brillouin oscillations in the experiment are strongest at intermediate harmonics, between 36 eV and 43 eV (see Supplementary Information Section S2.1), which correspond to the vanadium $M_{2,3}$-edge. In contrast, in the simulations of a uniform film, the signal amplitude increases monotonically with harmonic energy, while in the simulations of structured films, the strongest signal amplitude depends on the modeled thickness (for example, the 39.8 eV harmonic exhibits the highest oscillation amplitude for a 90 nm thickness, as shown in Figure 3C). One potential reason that the numerical simulations do not quantitatively reproduce the signal amplitudes is that the modeled geometry consists of perfect rectangular pillars of a uniform height, rather than a surface with varying feature sizes. Another is that RCWA models the light-matter interaction near the resonance using refractive indices from the CXRO database, which are based on elemental scattering factors [24], rather than a full band structure calculation, including multiplet effects, which are known to be important in $VO_2$ near the $M_{2,3}$ edge [31], [61].

Equation 3 fits the experimental dispersion (shown in Figure 2C) with a longitudinal acoustic wave velocity of 2263 m/s, which is a reasonable value considering the spread of velocities reported in the literature. Budai et al. found that the longitudinal velocity in bulk $VO_2$ is 8000 m/s [54], which agrees with Maurer et al.’s measurements that indicate that it must be >4000 m/s [53]. However, Lysenko et al. found a longitudinal velocity of 1600 m/s for polycrystalline thin $VO_2$ films [56], and Abreu et al. measured a thin $VO_2$ film velocity of approximately 2300 m/s in the insulator phase (and much higher values in the metal phase) [55]. Our results also indicate a significant reduction in velocity compared with the bulk value, similar to previous works that report a decreased acoustic velocity due to nanostructuring and low film thickness [62], or due to polycrystallinity, sample variation, or strain [63]. With this velocity, the longitudinal acoustic pulse should travel >80 nm within the 40 ps experimental time window before encountering another interface. The film thickness is difficult to quantify due to the rough $VO_2$ surface, but we believe feature heights are often less than 80 nm. However, Figure S2 in the Supplementary Information shows select features that could reach this thickness.

While the propagation direction of the acoustic pulse (towards the sample surface or away from it) cannot be directly determined from the experimental data, we modeled the acoustic wave in our simulations as originating at the film-substrate interface and propagating upward toward the sample surface. This geometry is supported by two factors. First, RCWA simulations of the pump pulse absorption within the nanostructured film indicate that excitation is strongest near the film-substrate interface (see Supplementary Information Section S3.5). Furthermore, modeling an upward-propagating pulse produces a negative temporal chirp (frequency decreases over time) in the simulated CWTs (Figure 3D), which matches the behavior observed in the experimental data (Figure 2A and 2B). Conversely, simulating an acoustic pulse originating at the sample surface and propagating downward yields a positive chirp, contradicting the experimental results (see Supplementary Section S3.3 for more discussion of the origin of the pulse). The nanostructured nature of the $VO_2$ surface is not precisely accounted for in the modeling and could attenuate the amplitude of the oscillations for an upward propagating acoustic wave. Furthermore, as the top surface is quite rough, a coherent, internal reflection of an upward traveling acoustic pulse within the film is unlikely.

## Conclusion

We demonstrated time-domain Brillouin scattering using a tabletop EUV light source to characterize a nanostructured $VO_2$ thin film. The nanostructured nature of the $VO_2$ film facilitated the detection of an acoustic pulse within the film, despite the strong absorption of EUV light by $VO_2$. The change in reflectivity of each EUV probe harmonic due to the propagating acoustic pulse is measured as a chirped oscillation with a different frequency for each photon energy, which is evidence of Brillouin scattering. The frequency of these chirped oscillations is extracted using a continuous wavelet transform. We compare the experimental frequencies to those simulated using both an analytical equation for the Brillouin frequency in an opaque material and an RCWA model of a nanostructured film and recreate the change in frequency as a function of EUV harmonic energy. This tabletop EUV-TDBS technique allows for the extraction of subsurface structural and elastic properties of nanostructured materials for applications in next-generation computing and materials engineering.

## Methods

### Sample Fabrication and Characterization

The $VO_2$ thin film was grown on a c-plane $Al_2O_3$ (0001) single-crystal substrate using pulsed laser deposition (PLD). The chamber base pressure prior to PLD growth was $3 \times 10^{-7}$ Torr. The deposition was carried out at 500 °C and 10 mTorr $O_2$ partial pressure. These conditions were maintained during cooling down at 10 °C/min. A $V_2O_5$ ceramic target was ablated by a KrF excimer laser at a fluence of 1.5 J/cm$^2$ and at a repetition rate of 2 Hz. Additional information about the fabrication procedure is reported elsewhere [64].

AFM and STEM were used to characterize the sample’s surface profile. AFM measurements confirmed the nanoscale topography apparent in the STEM images, revealing features with an area-weighted average size of 137 nm ± 40 nm and an average height of 58.3 nm ± 8.8 nm. We suspect that due to the size of the AFM tip, it could not reach the sapphire substrate, so that we likely probed features with heights larger than 80 nm with EUV-TDBS (see Supplementary Information Section S1.1 for details). We emphasize that this varied, nanoscale surface profile arises naturally during deposition, rather than from any deliberate fabrication, and the exact surface profile depends heavily on the substrate material and specific growth conditions [45], [46]. To verify film quality, we measured the electrical conductivity across the phase transition; the electrical conductivity increases by about three orders of magnitude and exhibits a hysteresis behavior consistent with $VO_2$ films measured in the literature [34], [65], [66], [67] (see Supplementary Information Section S1.3 for more details).

### Experiment

Time-resolved EUV reflectivity measurements of the $VO_2$ film were performed at the X-MATTER beamline [47]. The experiment was driven by a 5 kHz Ti:Sapphire regenerative amplifier, whose output was split into two beam paths to generate the pump and probe. The near-infrared pump beam consisted of the fundamental 785 nm (1.55 eV), 39 fs pulses. To generate the EUV photons, the probe beam was directed into argon gas to drive high-harmonic generation (HHG). This process produced an EUV broad bandwidth spectrum comprising the $15^{th}$ to $29^{th}$ harmonics of the driving beam, providing probe photon energies of approximately 26 eV to 47 eV with a pulse duration of approximately 20 fs [68]. The near-infrared pump pulses impulsively excited the $VO_2$ film at an incident fluence of 7 $mJ/cm^2$ to 11 $mJ/cm^2$ ($1/e^2$ radius of 315 $\mu$m to 410 $\mu$m) without exciting the wide-bandgap sapphire substrate. Extensive damage tests confirmed that the pump did not permanently modify the film surface (see Supplementary Information Section S1.2) [69].

The EUV probe pulses were focused to an approximately 40 $\mu$m radius spot on the $VO_2$ sample surface and spatially overlapped with the pump excitation. After reflecting from the sample, the intensities of the spatially separated EUV harmonics were recorded simultaneously on a CCD camera. By varying the time delay between the pump and probe pulses, the transient EUV reflectivity $\Delta R(t)$ for each harmonic energy is calculated as

$$\Delta R(t) = \frac{I_{\text{on}}(t) - I_{\text{off}}(t)}{I_{\text{off}}(t)}, \tag{4}$$

where $I_{\text{on}}(t)$ and $I_{\text{off}}(t)$ are time-dependent reflected intensities of each harmonic when the pump is present and when the pump is blocked, respectively. Time zero was defined as the arrival of the pump pulse, such that positive delay times correspond to the sample’s subsequent relaxation dynamics.

To confirm that the observed oscillations originated from Brillouin scattering, transient reflectivity measurements were performed at two different probe incidence angles (50.75° and 55.5°). As expected for Brillouin scattering, increasing the incidence angle alters the optical path length of the reflected probe beam, resulting in a characteristic shift in the measured oscillation frequencies across the EUV harmonics.

The primary data shown and analyzed in Figures 1 and 2 were collected at room temperature, which is below the phase transition temperature of $VO_2$, ensuring that the film was in its insulating state prior to optical excitation. To investigate the optically induced dynamics in the metallic phase, identical measurements were performed with the sample heated to 82 °C, above the phase transition temperature (see Supplementary Information Section S2.1). For these high-temperature measurements, the sample was directly heated using a dual-stage thermoelectric device (Thorlabs TEC2), and the temperature was actively stabilized using a control loop that monitored a thermistor mounted adjacent to the sample.

## Acknowledgements

The authors acknowledge support from the STROBE National Science Foundation Science & Technology Center, Grant No. DMR-1548924. A.G., B.M. and J.S. acknowledge support from the CHIPS Metrology Program, part of CHIPS for America, National Institute of Standards and Technology, U.S. Department of Commerce. Certain equipment, instruments, software, or materials are identified in this paper in order to specify the experimental procedure adequately. Such identification is not intended to imply recommendation or endorsement of any product or service by NIST, nor is it intended to imply that the materials or equipment identified are necessarily the best available for the purpose. The sample fabrication was performed, in part, at the Center for Integrated Nanotechnologies, an Office of Science User Facility operated for the U.S. Department of Energy (DOE) Office of Science. Los Alamos National Laboratory is managed by Triad National Security, LLC for the U.S. Department of Energy's NNSA, under contract 89233218CNA000001. The AFM measurement was performed at COSINC-CHR, CU Boulder (RRID:SCR_018985). The authors thank Michael Tanksalvala, Theodore Culman, Hans Nembach, and Alexei Maznev for stimulating discussions on time-domain Brillouin light scattering in opaque media.

## Conflicts of interest

H.K. are partially employed by KM Labs, the company which manufactured the Ti:sapphire amplifier used in this work.

## References

[1] C. Kübel *et al.*, “Recent Advances in Electron Tomography: TEM and HAADF-STEM Tomography for Materials Science and Semiconductor Applications,” *Microsc. Microanal.*, vol. 11, no. 5, pp. 378–400, Oct. 2005, doi: 10.1017/S1431927605050361.

[2] Z. l. Wang, “New Developments in Transmission Electron Microscopy for Nanotechnology,” *Adv. Mater.*, vol. 15, no. 18, pp. 1497–1514, 2003, doi: 10.1002/adma.200300384.

[3] G. Stan and S. W. King, “Atomic force microscopy for nanoscale mechanical property characterization,” *J. Vac. Sci. Technol. B*, vol. 38, no. 6, p. 060801, Nov. 2020, doi: 10.1116/6.0000544.

[4] S. A. Dönges *et al.*, “Ultrafast Nanoimaging of the Photoinduced Phase Transition Dynamics in VO2,” *Nano Lett.*, vol. 16, no. 5, pp. 3029–3035, May 2016, doi: 10.1021/acs.nanolett.5b05313.

[5] D. G. Cahill *et al.*, “Nanoscale thermal transport. II. 2003–2012,” *Appl. Phys. Rev.*, vol. 1, no. 1, p. 011305, Jan. 2014, doi: 10.1063/1.4832615.

[6] B. Fluegel, A. V. Mialitsin, D. A. Beaton, J. L. Reno, and A. Mascarenhas, “Electronic Raman scattering as an ultra-sensitive probe of strain effects in semiconductors,” *Nat. Commun.*, vol. 6, no. 1, p. 7136, May 2015, doi: 10.1038/ncomms8136.

[7] E. U. Donev, J. I. Ziegler, R. F. Haglund, and L. C. Feldman, “Size effects in the structural phase transition of VO2 nanoparticles studied by surface-enhanced Raman scattering,” *J. Opt. Pure Appl. Opt.*, vol. 11, no. 12, p. 125002, Sep. 2009, doi: 10.1088/1464-4258/11/12/125002.

[8] H. T. Grahn, H. J. Maris, and J. Tauc, “Picosecond ultrasonics,” *IEEE J. Quantum Electron.*, vol. 25, no. 12, pp. 2562–2569, Dec. 1989, doi: 10.1109/3.40643.

[9] O. Matsuda, M. C. Larciprete, R. Li Voti, and O. B. Wright, “Fundamentals of picosecond laser ultrasonics,” *Ultrasonics*, vol. 56, pp. 3–20, Feb. 2015, doi: 10.1016/j.ultras.2014.06.005.

[10] E. E. Nelson *et al.*, “Tabletop deep-ultraviolet transient grating for ultrafast nanoscale carrier-transport measurements in ultrawide-band-gap materials,” *Phys. Rev. Appl.*, vol. 22, no. 5, p. 054007, Nov. 2024, doi: 10.1103/PhysRevApplied.22.054007.

[11] A. A. Maznev *et al.*, “Generation and detection of 50 GHz surface acoustic waves by extreme ultraviolet pulses,” *Appl. Phys. Lett.*, vol. 119, no. 4, p. 044102, Jul. 2021, doi: 10.1063/5.0060575.

[12] R. I. Tobey, M. E. Siemens, O. Cohen, M. M. Murnane, H. C. Kapteyn, and K. A. Nelson, “Ultrafast extreme ultraviolet holography: dynamic monitoring of surface deformation”.

[13] J. A. Rogers, A. A. Maznev, M. J. Banet, and K. A. Nelson, “Optical Generation and Characterization of Acoustic Waves in Thin Films: Fundamentals and Applications,” *Annu. Rev. Mater. Res.*, vol. 30, pp. 117–157, 2000, doi: 10.1146/annurev.matsci.30.1.117.

[14] D. Nardi *et al.*, “Probing Thermomechanics at the Nanoscale: Impulsively Excited Pseudosurface Acoustic Waves in Hypersonic Phononic Crystals,” *Nano Lett.*, vol. 11, no. 10, pp. 4126–4133, Oct. 2011, doi: 10.1021/nl201863n.

[15] G. A. Antonelli, P. Zannitto, and H. J. Maris, “New method for the generation of surface acoustic waves of high frequency,” *Phys. B Condens. Matter*, vol. 316–317, pp. 377–379, May 2002, doi: 10.1016/S0921-4526(02)00512-4.

[16] F. Bencivenga, A. Battistoni, D. Fioretto, A. Gessini, J. R. Sandercock, and C. Masciovecchio, “A high resolution ultraviolet Brillouin scattering set-up,” *Rev. Sci. Instrum.*, vol. 83, no. 10, p. 103102, Oct. 2012, doi: 10.1063/1.4756690.

[17] J. G. Dil, “Brillouin scattering in condensed matter,” *Rep. Prog. Phys.*, vol. 45, no. 3, p. 285, Mar. 1982, doi: 10.1088/0034-4885/45/3/002.

[18] R. Pastorelli, A. C. Ferrari, M. G. Beghi, C. E. Bottani, and J. Robertson, “Elastic constants of ultrathin diamond-like carbon films,” *Diam. Relat. Mater.*, vol. 9, no. 3, pp. 825–830, Apr. 2000, doi: 10.1016/S0925-9635(99)00245-9.

[19] V. E. Gusev, T. Thréard, D. H. Hurley, and S. Raetz, “Time-domain Brillouin scattering theory for probe light and acoustic beams propagating at an angle and acousto-optic interaction at material interfaces,” *Photoacoustics*, vol. 33, p. 100563, Oct. 2023, doi: 10.1016/j.pacs.2023.100563.

[20] V. E. Gusev and P. Ruello, “Advances in applications of time-domain Brillouin scattering for nanoscale imaging,” *Appl. Phys. Rev.*, vol. 5, no. 3, p. 031101, Jul. 2018, doi: 10.1063/1.5017241.

[21] S. Sandeep *et al.*, “Time-domain Brillouin scattering for evaluation of materials interface inclination: Application to photoacoustic imaging of crystal destruction upon non-hydrostatic compression,” *Photoacoustics*, vol. 33, p. 100547, Oct. 2023, doi: 10.1016/j.pacs.2023.100547.

[22] A. M. Lomonosov *et al.*, “Nanoscale Noncontact Subsurface Investigations of Mechanical and Optical Properties of Nanoporous Low-k Material Thin Film,” *ACS Nano*, vol. 6, no. 2, pp. 1410–1415, Feb. 2012, doi: 10.1021/nn204210u.

[23] A. Khanolkar *et al.*, “Temperature-dependent elastic constants of thorium dioxide probed using time-domain Brillouin scattering,” *J. Appl. Phys.*, vol. 133, no. 19, p. 195101, May 2023, doi: 10.1063/5.0148866.

[24] B. L. Henke, E. M. Gullikson, and J. C. Davis, “X-Ray Interactions: Photoabsorption, Scattering, Transmission, and Reflection at $E$ = 50-30,000 eV, $Z$ = 1-92,” *At. Data Nucl. Data Tables*, vol. 54, no. 2, pp. 181–342, Jul. 1993, doi: 10.1006/adnd.1993.1013.

[25] D. Fainozzi *et al.*, “Stimulated Brillouin Scattering in the Time Domain at 1 $nm^{-1}$ Wave Vector,” *Phys Rev Lett*, vol. 132, no. 3, p. 033802, Jan. 2024, doi: 10.1103/PhysRevLett.132.033802.

[26] F. Capotondi *et al.*, “Time-Domain Extreme-Ultraviolet Diffuse Scattering Spectroscopy of Nanoscale Surface Phonons,” *Phys. Rev. Lett.*, vol. 135, no. 26, p. 266101, Dec. 2025, doi: 10.1103/dq8w-62bm.

[27] K. Liu, S. Lee, S. Yang, O. Delaire, and J. Wu, “Recent progresses on physics and applications of vanadium dioxide,” *Mater. Today*, vol. 21, no. 8, pp. 875–896, Oct. 2018, doi: 10.1016/j.mattod.2018.03.029.

[28] F. Cilento *et al.*, “Ultrafast insulator-to-metal phase transition as a switch to measure the spectrogram of a supercontinuum light pulse,” *Appl. Phys. Lett.*, vol. 96, no. 2, p. 021102, Jan. 2010, doi: 10.1063/1.3291105.

[29] C. Xu *et al.*, “Transient dynamics of the phase transition in VO2 revealed by mega-electron-volt ultrafast electron diffraction,” *Nat. Commun.*, vol. 14, no. 1, p. 1265, Mar. 2023, doi: 10.1038/s41467-023-37000-2.

[30] A. S. Johnson *et al.*, “Ultrafast X-ray imaging of the light-induced phase transition in VO2,” *Nat. Phys.*, Dec. 2022, doi: 10.1038/s41567-022-01848-w.

[31] M. F. Jager *et al.*, “Tracking the insulator-to-metal phase transition in $VO_2$ with few-femtosecond extreme UV transient absorption spectroscopy,” *Proc. Natl. Acad. Sci.*, vol. 114, no. 36, pp. 9558–9563, Sep. 2017, doi: 10.1073/pnas.1707602114.

[32] J. Xu, D. Chen, and S. Meng, “Decoupled ultrafast electronic and structural phase transitions in photoexcited monoclinic $VO_2$,” *Sci. Adv.*, vol. 8, no. 44, p. eadd2392, Nov. 2022, doi: 10.1126/sciadv.add2392.

[33] C. Brahms *et al.*, “Decoupled few-femtosecond phase transitions in vanadium dioxide,” *Nat. Commun.*, vol. 16, no. 1, p. 3714, Apr. 2025, doi: 10.1038/s41467-025-58895-z.

[34] S. Lysenko, V. Vikhnin, A. Rúa, F. Fernández, and H. Liu, “Critical behavior and size effects in light-induced transition of nanostructured $VO_2$ films,” *Phys. Rev. B*, vol. 82, no. 20, p. 205425, Nov. 2010, doi: 10.1103/PhysRevB.82.205425.

[35] M. Rodriguez-Vega *et al.*, “Effect of inhomogeneities and substrate on the dynamics of the metal-insulator transition in $VO_2$ thin films,” *Phys. Rev. B*, vol. 92, no. 11, p. 115420, Sep. 2015, doi: 10.1103/PhysRevB.92.115420.

[36] A. Cavalleri, Th. Dekorsy, H. H. W. Chong, J. C. Kieffer, and R. W. Schoenlein, “Evidence for a structurally-driven insulator-to-metal transition in VO 2 : A view from the ultrafast timescale,” *Phys. Rev. B*, vol. 70, no. 16, p. 161102, Oct. 2004, doi: 10.1103/PhysRevB.70.161102.

[37] E. Sistrunk *et al.*, “Broadband extreme ultraviolet probing of transient gratings in vanadium dioxide,” *Opt. Express*, vol. 23, no. 4, p. 4340, Feb. 2015, doi: 10.1364/OE.23.004340.

[38] Z. Yan *et al.*, “Optical dispersion of a metallic $VO_2$ film in the near-IR range,” *Opt. Lett.*, vol. 50, no. 11, p. 3580, Jun. 2025, doi: 10.1364/OL.561020.

[39] I. Balberg and S. Trokman, “High-contrast optical storage in VO2 films,” *J. Appl. Phys.*, vol. 46, no. 5, pp. 2111–2119, May 1975, doi: 10.1063/1.321849.

[40] Y. Jung, H. Han, A. Sharma, J. Jeong, S. S. P. Parkin, and J. K. S. Poon, “Integrated Hybrid VO2–Silicon Optical Memory,” *ACS Photonics*, vol. 9, no. 1, pp. 217–223, Jan. 2022, doi: 10.1021/acsphotonics.1c01410.

[41] Y. Wu *et al.*, “Review for metamaterials and metasurfaces based on vanadium dioxide phase change materials,” *Opt. Laser Technol.*, vol. 179, p. 111376, Dec. 2024, doi: 10.1016/j.optlastec.2024.111376.

[42] S. A. Pollack, D. B. Chang, F. A. Chudnovky, and I. A. Khakhaev, “Passive Q switching and mode-locking of Er:glass lasers using VO2 mirrors,” *J. Appl. Phys.*, vol. 78, no. 6, pp. 3592–3599, Sep. 1995, doi: 10.1063/1.359934.

[43] O. B. Danilov and A. I. Sidorov, “Controlled diffractive optical elements containing a vanadium dioxide film,” *Tech. Phys.*, vol. 44, no. 11, pp. 1345–1350, Nov. 1999, doi: 10.1134/1.1259521.

[44] T. D. Manning, I. P. Parkin, M. E. Pemble, D. Sheel, and D. Vernardou, “Intelligent Window Coatings: Atmospheric Pressure Chemical Vapor Deposition of Tungsten-Doped Vanadium Dioxide,” *Chem. Mater.*, vol. 16, no. 4, pp. 744–749, Feb. 2004, doi: 10.1021/cm034905y.

[45] J. A. Hofer *et al.*, “Ultrathin VO2 Films on Functional Substrates,” *ACS Appl. Mater. Interfaces*, vol. 17, no. 15, pp. 22992–23002, Apr. 2025, doi: 10.1021/acsami.5c02682.

[46] X. Geng *et al.*, “Tuning Phase Transition and Thermochromic Properties of Vanadium Dioxide Thin Films via Cobalt Doping,” *ACS Appl. Mater. Interfaces*, vol. 14, no. 17, pp. 19736–19746, May 2022, doi: 10.1021/acsami.2c03113.

[47] P. C. Johnsen, S. A. Ryan, C. Gentry, A. Grafov, H. Kapteyn, and M. Murnane, “A beamline for ultrafast extreme ultraviolet magneto-optical spectroscopy in reflection near the shot noise limit,” *Rev. Sci. Instrum.*, vol. 94, no. 3, p. 033001, Mar. 2023, doi: 10.1063/5.0127119.

[48] S. A. Ryan *et al.*, “Direct measurement of the timescale of spin reorientation in TbM n 6 S n 6,” *Phys. Rev. B*, vol. 114, no. 7, p. 074439, Aug. 2026, doi: 10.1103/78my-hj8k.

[49] S. Suga *et al.*, “~8 keV photoemission of the metal–insulator transition system VO2,” *New J. Phys.*, vol. 11, no. 10, p. 103015, Oct. 2009, doi: 10.1088/1367-2630/11/10/103015.

[50] The Mathworks Inc., *Matlab*. (2019). [Online]. Available: https://www.mathworks.com

[51] J. M. Lilly, *jLab: A data analysis package for MATLAB*. (2016). MATLAB. [Online]. Available: https://jmlilly.net/code

[52] P. Halevi and A. Mendoza-Hernández, “Temporal and spatial behavior of the Poynting vector in dissipative media: refraction from vacuum into a medium,” *J Opt Soc Am*, vol. 71, no. 10, pp. 1238–1242, Oct. 1981, doi: 10.1364/JOSA.71.001238.

[53] D. Maurer, A. Leue, R. Heichele, and V. Müller, “Elastic behavior near the metal-insulator transition of $VO_2$,” *Phys Rev B*, vol. 60, no. 19, pp. 13249–13252, Nov. 1999, doi: 10.1103/PhysRevB.60.13249.

[54] J. D. Budai *et al.*, “Metallization of vanadium dioxide driven by large phonon entropy,” *Nature*, vol. 515, no. 7528, pp. 535–539, Nov. 2014, doi: 10.1038/nature13865.

[55] E. Abreu *et al.*, “Ultrafast electron-lattice coupling dynamics in $VO_2$ and $V_2O_3$ thin films,” *Phys Rev B*, vol. 96, no. 9, p. 094309, Sep. 2017, doi: 10.1103/PhysRevB.96.094309.

[56] S. Lysenko, N. Kumar, A. Rúa, J. Figueroa, J. Lu, and F. Fernández, “Ultrafast structural dynamics of VO 2,” *Phys. Rev. B*, vol. 96, no. 7, p. 075128, Aug. 2017, doi: 10.1103/PhysRevB.96.075128.

[57] I. A. Mogunov *et al.*, “Large non-thermal contribution to picosecond strain pulse generation using the photo-induced phase transition in VO2,” *Nat. Commun.*, vol. 11, no. 1, p. 1690, Apr. 2020, doi: 10.1038/s41467-020-15372-z.

[58] C. Thomsen, H. T. Grahn, H. J. Maris, and J. Tauc, “Surface generation and detection of phonons by picosecond light pulses,” *Phys Rev B*, vol. 34, no. 6, pp. 4129–4138, Sep. 1986, doi: 10.1103/PhysRevB.34.4129.

[59] J. P. Hugonin and P. Lalanne, “RETICOLO software for grating analysis.” 2025. [Online]. Available: https://arxiv.org/abs/2101.00901

[60] A. Beardo *et al.*, “A General and Predictive Understanding of Thermal Transport from 1D- and 2D-Confined Nanostructures: Theory and Experiment,” *ACS Nano*, vol. 15, no. 8, pp. 13019–13030, Aug. 2021, doi: 10.1021/acsnano.1c01946.

[61] F. D. Groot, “Multiplet effects in X-ray spectroscopy,” *Coord. Chem. Rev.*, vol. 249, no. 1–2, pp. 31–63, Jan. 2005, doi: 10.1016/j.ccr.2004.03.018.

[62] T. D. Frazer *et al.*, “Full characterization of ultrathin 5-nm low-k dielectric bilayers: Influence of dopants and surfaces on the mechanical properties,” *Phys. Rev. Mater.*, vol. 4, no. 7, p. 073603, Jul. 2020, doi: 10.1103/PhysRevMaterials.4.073603.

[63] M. Liu *et al.*, “Phase transition in bulk single crystals and thin films of $VO_2$ by nanoscale infrared spectroscopy and imaging,” *Phys. Rev. B*, vol. 91, no. 24, p. 245155, Jun. 2015, doi: 10.1103/PhysRevB.91.245155.

[64] S. Kunwar *et al.*, “Reconfigurable Resistive Switching in VO2/La0.7Sr0.3MnO3/Al2O3 (0001) Memristive Devices for Neuromorphic Computing,” *ACS Appl. Mater. Interfaces*, vol. 16, no. 15, pp. 19103–19111, Apr. 2024, doi: 10.1021/acsami.3c19032.

[65] S. Lee *et al.*, “Anomalously low electronic thermal conductivity in metallic vanadium dioxide,” *Science*, vol. 355, no. 6323, pp. 371–374, Jan. 2017, doi: 10.1126/science.aag0410.

[66] S. Lysenko, A. Rua, F. Fernandez, and H. Liu, “Optical nonlinearity and structural dynamics of VO2 films,” *J. Appl. Phys.*, vol. 105, no. 4, p. 043502, Feb. 2009, doi: 10.1063/1.3078141.

[67] H. Liu *et al.*, “Laser excitation and excited state dynamics in vanadium dioxide thin film,” *J. Lumin.*, vol. 119–120, pp. 404–411, Jul. 2006, doi: 10.1016/j.jlumin.2006.01.025.

[68] A. Rundquist *et al.*, “Phase-Matched Generation of Coherent Soft X-rays,” *Science*, vol. 280, no. 5368, pp. 1412–1415, May 1998, doi: 10.1126/science.280.5368.1412.

[69] S. Bhupathi *et al.*, “Femtosecond Laser-Induced Vanadium Oxide Metamaterial Nanostructures and the Study of Optical Response by Experiments and Numerical Simulations,” *ACS Appl. Mater. Interfaces*, vol. 12, no. 37, pp. 41905–41918, Sep. 2020, doi: 10.1021/acsami.0c03844.

# Supplementary Information

## S1. Metrology

### S1.1 – Atomic Force Microscopy

Atomic force microscopy (AFM) was used to measure the average size of structures in the $VO_2$ thin film, using a Nanosurf Drive AFM provided by Colorado Shared Instrumentation in Nanofabrication and Characterization (COSINC). As discussed in the main text, we call these structures ‘features.’ A variety of AFM scans were taken across the sample, including measurements at both central and edge locations, using a silicon tip with a 6 nm radius. The raw AFM scan is shown in Figure S1A. The AFM data was processed using a Gwyddion’s Flatten Base feature that combines a polynomial fit with a facet leveling procedure [1]. Feature properties were extracted using Gwyddion’s segmentation algorithm, which utilizes the Vincent–Soille algorithm, a watershed-based method, as shown in Figures S1B and S1C [2]. This method simulates the flooding of an inverted image, with careful consideration given to its implementation in a digital image.

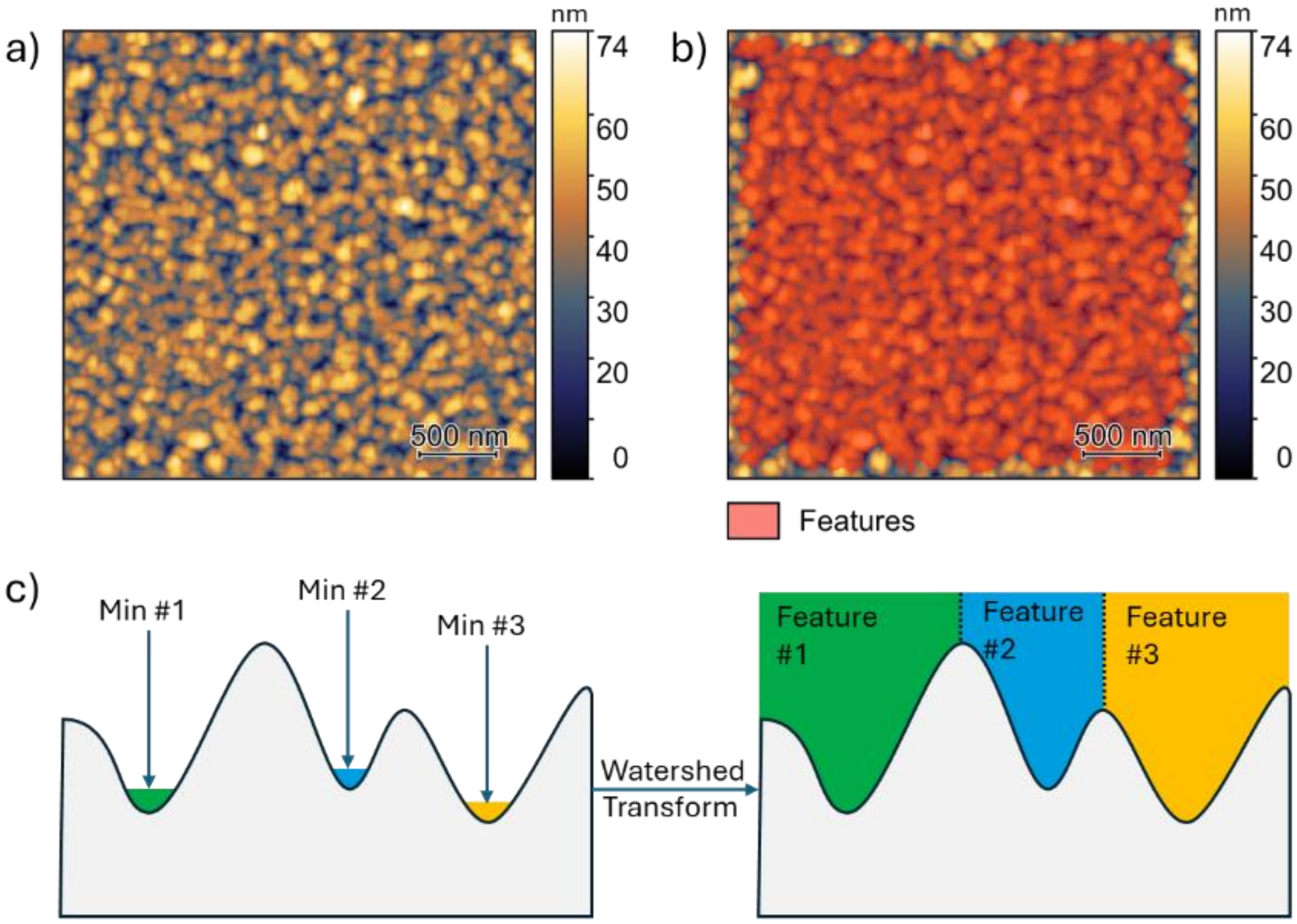

**Figure S1 – AFM measurement and processing method. (A)** Example AFM image of the sample measured in the EUV experiment. **(B)** Detected features overlaid on the AFM image, as identified by the watershed algorithm. **(C)** Illustration of the watershed process, which uses local minima in the inverted image as seed points and simulates flooding to segment features based on predefined parameters.

As shown in Figure S2, assuming a relatively normal distribution across the sample, the features had an area-weighted average equivalent square side length of 137 nm ± 40 nm, and area-weighted average height of 58.3 nm ± 8.8 nm, reported with 95% confidence intervals. The AFM measurements were limited in resolution by the <6 nm tip radius; consequently, any features smaller than 12 nm were not detectable. Furthermore, a tip of this size could not fully fit into the narrow spaces between adjacent features, which further limited the measured height profile Because AFM is a surface metrology, it cannot distinguish between the $VO_2$ film and the sapphire substrate.

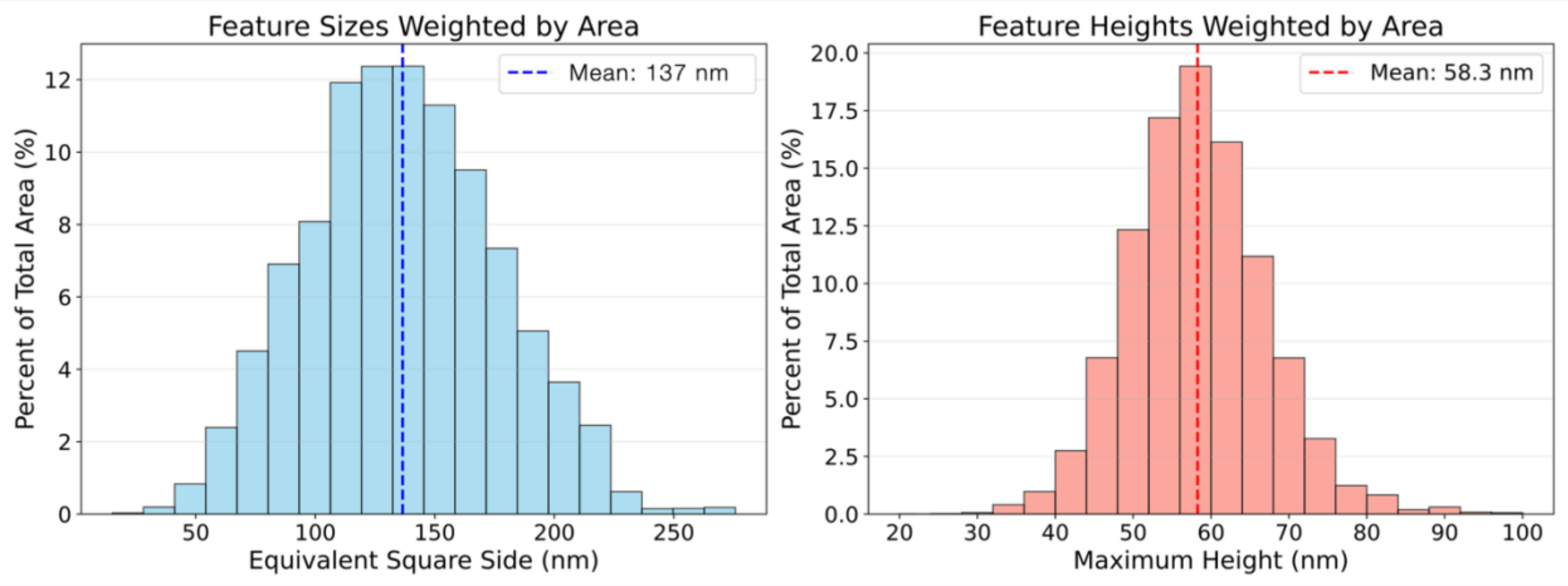

**Figure S2 – Complete AFM dataset covering a total scanned area of 19 $μm^2$ on the $VO_2$ sample, with features identified using a watershed segmentation algorithm. (A)** Distribution of the equivalent square side length for each feature, weighted by projected area. **(B)** Distribution of maximum feature height, referenced to the lowest scanned point, also weighted by projected area.

## S1.2 – Laser Damage Testing

Additional AFM data was collected from two other samples fabricated in the same run as the sample measured using EUV TDBS but not used in the main experiment. Laser exposure at similar fluence and duration on an unmeasured sample confirmed that the exposure conditions did not alter feature size. To perform the laser testing, we first used AFM to measure the surface profile of a $VO_2$ film fabricated with pulsed laser deposition under the same conditions as described in the main text, then we placed the sample in the Ti:Sapphire laser beam. The beam parameters used in this test were a laser spot size of approximately 400 μm, a 35 fs pulse duration and a 30 minute exposure to 100 mW power (31.8 $mJ/cm^2$ fluence), which matches the conditions in the experiment that the original $VO_2$ film was exposed to. After laser exposure, we used the AFM to remeasure the sample and saw no change to the feature size and height distribution, so we can conclude that our experiment did not damage the sample. We note that this test fluence is significantly higher than the maximum fluence used during the TDBS experiments, providing high confidence that the sample was not damaged during the measurement [3].

### S1.3 – Electrical Hysteresis

The insulator-to-metal phase transition (IMT) of $VO_2$ in which the electrical conductivity increases three orders of magnitude is one of the most reported characteristics of $VO_2$ films and provides a direct point of comparison with the literature. Because the magnitude of the resistivity change, and the width and sharpness of the hysteresis loop depend on film composition [4], crystallinity [5], and strain [6], this measurement also serves as a check of film quality. To verify our sample, the electrical resistivity was measured across the transition (approximately 68 °C) using a Jandel HM21 four-point probe. The sample was slowly heated and then cooled on a hot plate, with the temperature recorded by a thermocouple placed on the $VO_2$ surface. As shown in Figure S3, the results show a clear counterclockwise hysteresis loop, consistent with high-quality $VO_2$ films reported in the literature [7], [8], [9], [10], [11], [12].

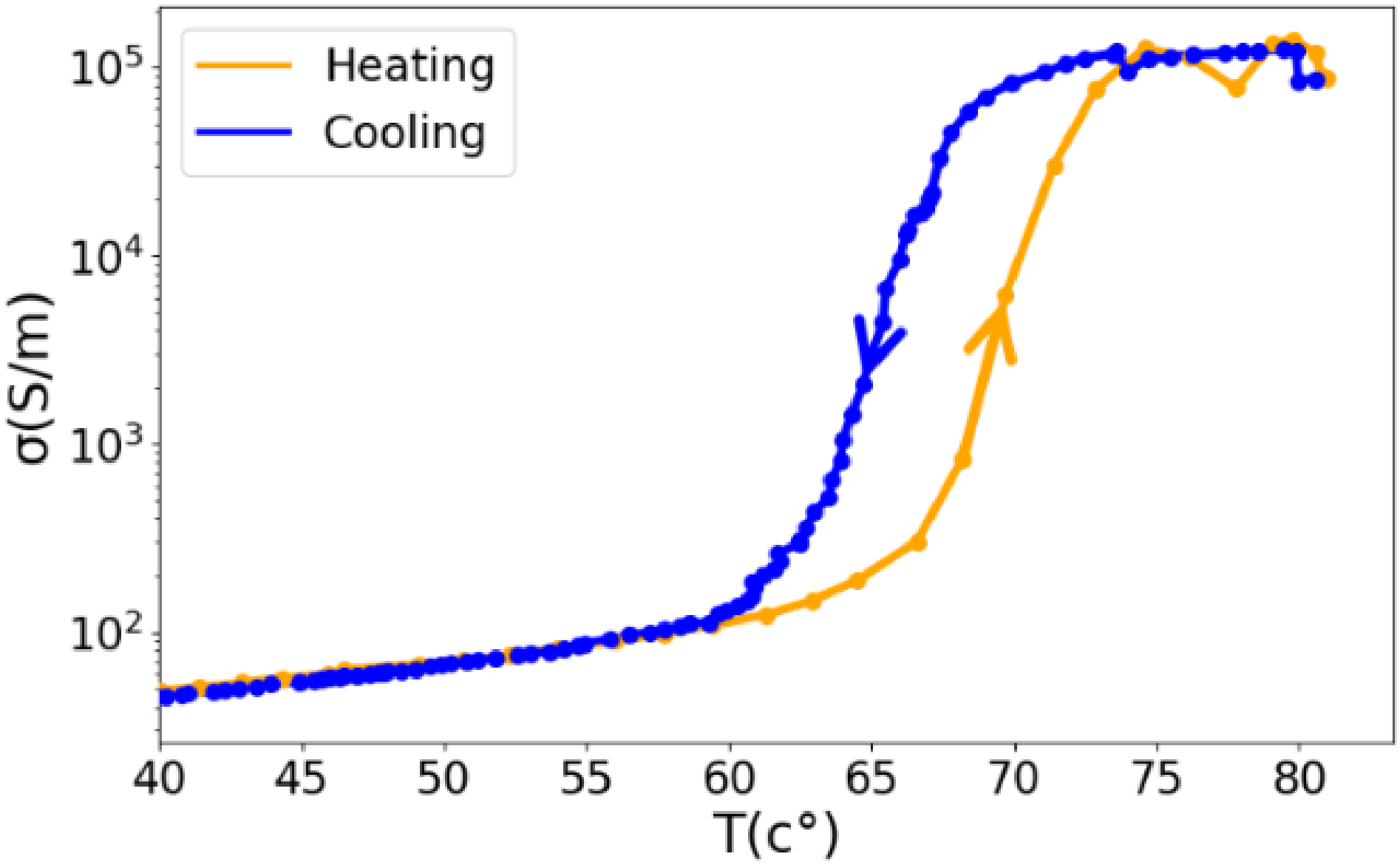

**Figure S3 – Four-point probe electrical conductivity measurement, assuming a film thickness of 50 nm.** The sample exhibits a clear counterclockwise hysteresis loop transitioning near 68 °C, consistent with the expected behavior of a continuous, high-quality $VO_2$ film upon heating and cooling.

## S2. Full Datasets

### S2.1 – Experimental Measurements

In this section, we plot all of the time-resolved reflectivity data acquired in this study. There are 6 datasets total (labeled A through F in Table S1), each containing reflectivity measurements for multiple probe photon energies acquired simultaneously. Measurements were conducted for two different ambient temperatures, room temperature and 82 °C, corresponding to initial states below and above the $VO_2$ insulator-to-metal phase transition temperature, respectively. For both sample temperatures, two datasets were collected at a 50.75° incidence angle, and an additional dataset was measured at a 55.5° incidence angle. The 50.75° geometry corresponds to the standard configuration of the beamline sample chamber, which is optimized near Brewster's angle for magneto-optical measurements. To verify the angle-dependent frequency shift characteristic of TDBS, measurements were also performed at 55.5°, representing the maximum sample rotation achievable within the geometric constraints of the chamber. The specific experimental conditions for each dataset are summarized in Table S1.

| Dataset | Temperature | Incidence Angle |
| --- | --- | --- |
| A | Room Temperature | 50.75° |
| B | Room Temperature | 50.75° |
| C | Room Temperature | 55.5° |
| D | 82 °C | 50.75° |
| E | 82 °C | 50.75° |
| F | 82 °C | 55.5° |

**Table S1 – Summary of Datasets.** Summary of the experimental conditions, including ambient temperature and pump and probe incidence angle, for the six transient reflectivity datasets (A-F).

The experimental datasets generally cover the first 40 ps after excitation and are depicted in Figure S4. Dataset A also includes scans with lower time resolution covering longer delay ranges, as shown in Figure S5. In these scans, the Brillouin oscillations disappear rapidly after approximately 40 ps because the acoustic pulse has traversed even the thickest sections of the $VO_2$ film. As described in the main text, the transient reflectivity is calculated as the fractional change between the pumped and unpumped reflected EUV intensities (Eq. 4). To isolate the pump-induced dynamics and center the data for analysis, the average of the pre-pump (pre-time-zero) data for each dynamic measurement is set to zero. We achieve this by calculating the average of the $\Delta R(t)$ signal at negative delay times ($t \leq 0$ ps) and subtracting this mean value from the entire dataset. We note that a large portion of the experimental datasets exhibit a strong, sharp decrease in reflectivity during the first 9 ps that is not reproduced by the numerical simulations. This early timescale behavior is likely driven by the initial non-equilibrium charge dynamics and the rapid thermo-elastic expansion that ultimately launches the acoustic pulse.

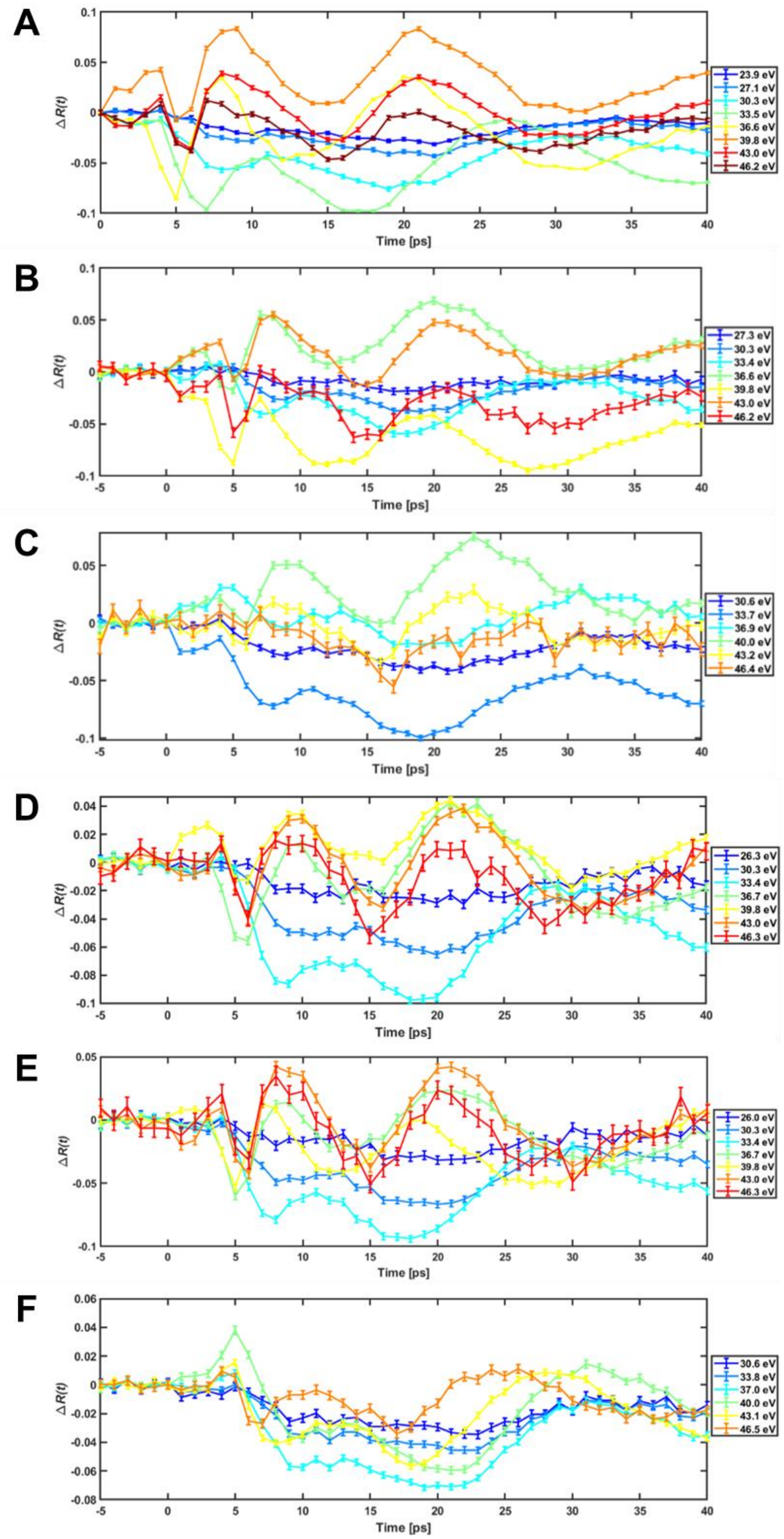

**Figure S4 – Full time-resolved EUV transient reflectivity datasets.** Panels (**A)-(F)** correspond to Datasets A-F, respectively, and the transient reflectivity is shown for each EUV harmonic probe energy for the first 40 ps following optical excitation by the near-infrared pump beam.

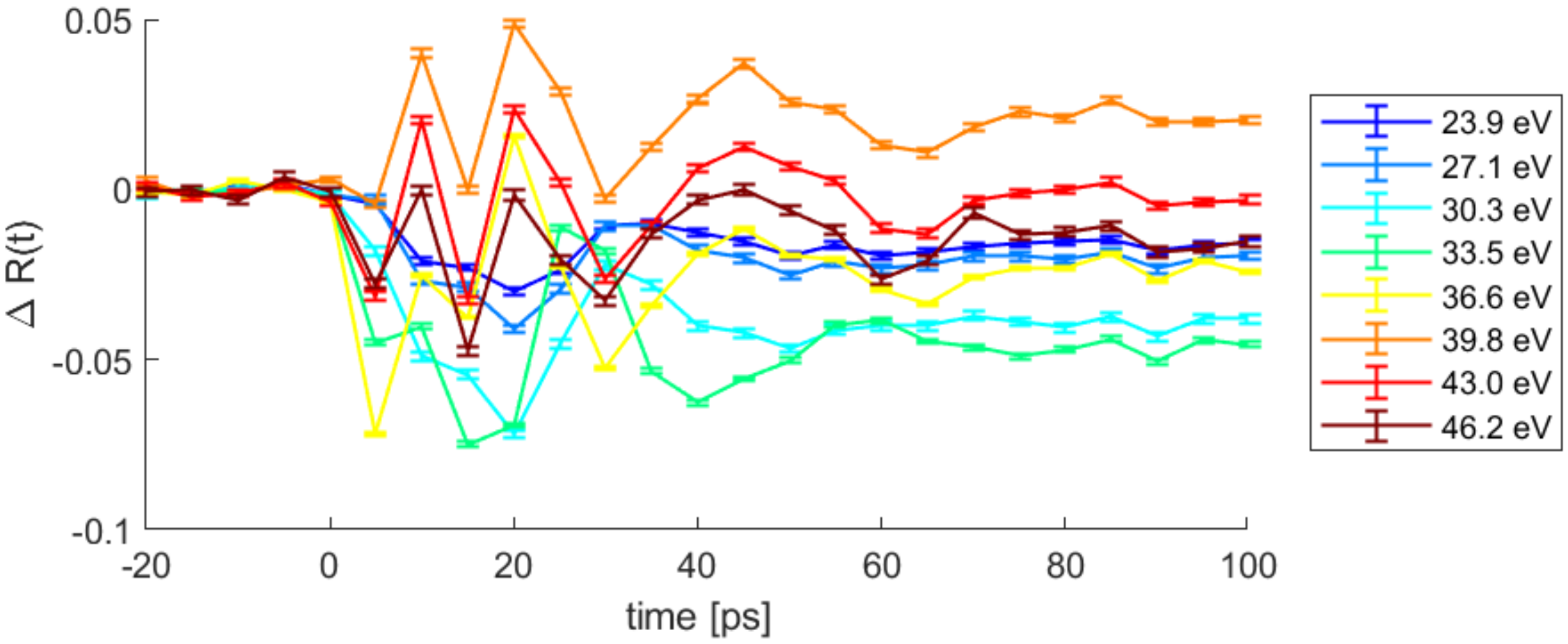

**Figure S5 – Time-resolved EUV transient reflectivity data to 100ps.** The data shown was taken concurrently with Dataset A. The transient reflectivity is shown for each EUV harmonic probe energy from 20 ps before to 100ps after optical excitation by the near-infrared pump beam with 5 ps time steps.

## S2.2 – Experimental Data Analysis

To extract the frequencies from the experimental signal shown above, we use a continuous wavelet transform (CWT) implemented in MATLAB [13], [14] for a single experimental trace at a specific harmonic energy, as described in the main text. We use an analytic Morse wavelet with a symmetry parameter of 3, time-bandwidth product of 5, and 48 voices-per-octave. We neglect the first 9 ps of each experimental data trace to allow for sufficient time for the acoustic wave to be generated after the pump excitation. These results are shown in Figure S6.

As the oscillations from the experimental data are often quite chirped and cover a broad range of frequencies, the ‘dominant’ frequency can be ambiguous. To find the strongest frequency, we find the maximum frequency in the central region of the CWT. We plot the extracted maximum frequency on top of the CWT indicated by the black point in each plot. We observe that the black dot reasonably captures the central frequency of oscillations. To show that our frequency extraction captures the relevant behavior of the data, we plot the extracted sinusoid (phase, amplitude, and frequency) from the CWT versus the raw data in Figure S7. In these plots, the definition of zero on the time axis is the temporal location of the black point on the CWT plots.

We avoid choosing a dominant frequency in the shaded grey areas of the CWTs in Figure S6. In the CWT method, when the wavelet is centered near the boundaries of the data scan, the wavelet extends outside of the time window. To compute wavelet coefficients near the boundary, we symmetrically reflect the data; therefore, these values near the boundaries can be unreliable. Moreover, lower frequencies are more affected by this phenomenon. We use the built-in MATLAB capability to compute the ‘cone of influence’. Defining a cone of influence for a CWT is difficult as wavelets technically spread across all times and thus are always somewhat influenced by boundaries. For these data, we use the $e^{-1}$ rule to describe regions ‘influenced’ or ‘not influenced’ by the boundary, which is conservative. The wavelet coefficients (only the amplitudes are plotted in the following figures) that are shaded gray in Figure S6 are within our defined cone of influence. When extracting the dominant frequencies, we ignore information in the cone of influence.

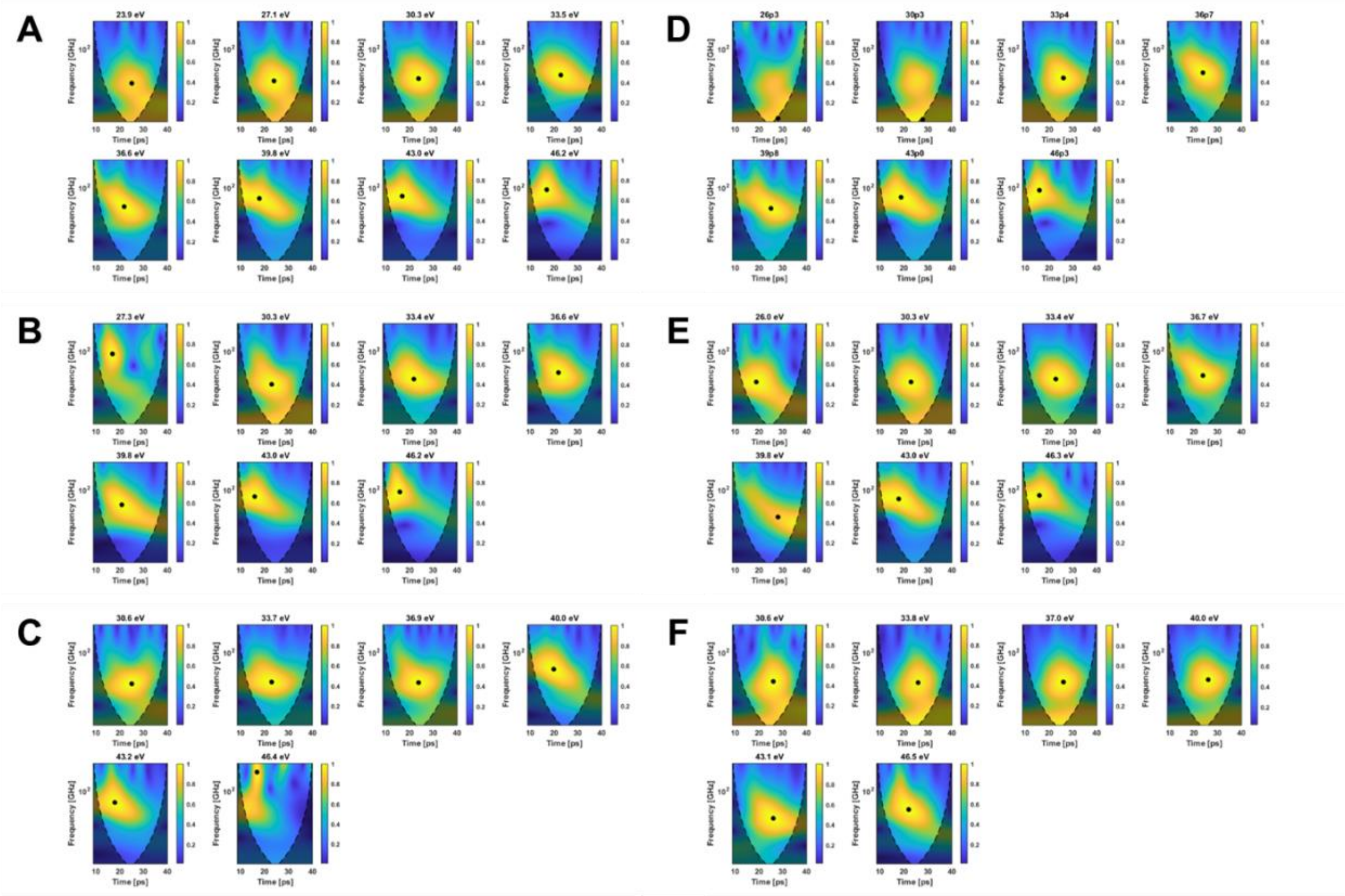

**Figure S6 – Continuous wavelet transform (CWT) analysis of the experimental datasets.** Panels (**A)-(F)** directly correspond to the datasets shown in Figure S4. The maximum frequency extracted from the central region of the CWT is denoted by the black dot in each plot. Gray shaded areas represent the cone of influence, where edge effects from the boundaries of the time window render the transform less reliable.

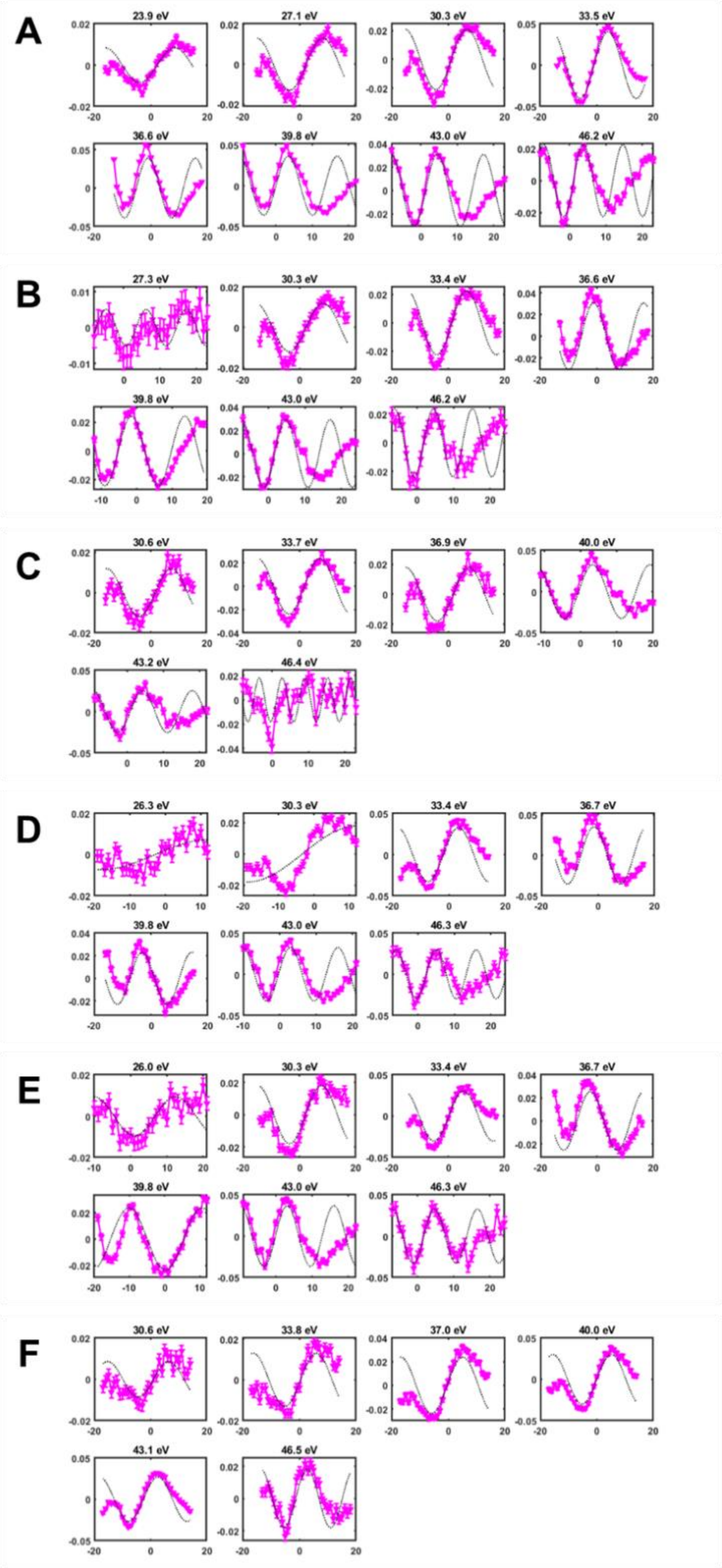

**Figure S7 – Comparison of the dominant oscillation frequency extracted using CWT analysis (black dotted lines) and experimental data (pink error bars).** The time axis has been shifted such that zero corresponds to the locations of the extracted peak frequencies for each CWT (the black dots in Figure S6). Panels (**A)-(F)** directly correspond to the datasets shown in Figure S4 and the CWTs in Figure S6.

As seen in Figure S6, the CWTs for the 27.3 eV harmonic in Dataset B and 46.4 eV harmonic in Dataset C are outliers compared to the other photon energies and data scans. In Figure S7, we see that the extracted frequency for these two specific harmonics in these data sets does not clearly follow the measured signal, unlike the other photon energies across the other data sets. We exclude these data points from the analysis in the main text as the frequency extraction is not consistent with the experimental data and there is no clear frequency present. Additionally, in Dataset D, the dominant frequencies for the 26.3 eV and 30.3 eV harmonics were within the cone of influence (seen in Figure S6D), and the extracted frequencies do not well represent the raw data (seen in Figure S7D). Therefore, these two data points were not included in the dispersion analysis.

Finally, Figure S8 shows a dispersion plot that includes both the room temperature data (also shown in Figure 2C in the main text) and the 82 °C data. The main conclusions of the manuscript are not affected by the inclusion of the higher temperature data sets. On average, the higher temperature data is slightly lower in frequency than the room temperature data, which may indicate a slight decrease in the longitudinal wave velocity.

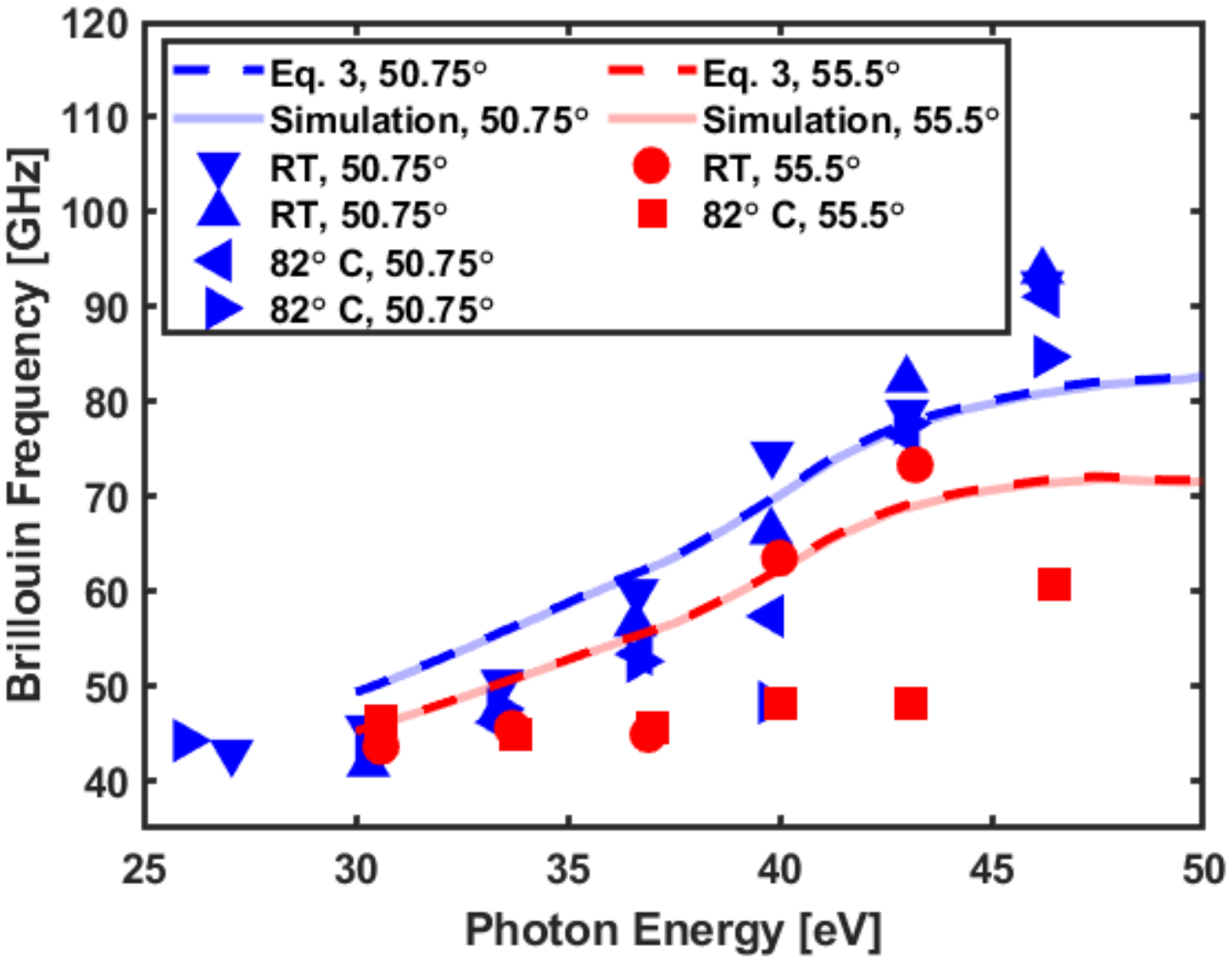

**Figure S8 – EUV-TDBS dispersion plot including data taken at both room temperature and 82 °C and probe incidence angles of 50.75° (blue) and 55.5° (red).** The experimental data is compared with the theoretical calculation and simulation results for all experimental parameters.

## S3. RCWA Modeling

### S3.1 – Details

The rigorous coupled wave analysis (RCWA) simulations employ a simplified model of the sample geometry and acoustic pulse to illustrate the qualitative features of the signal, $\Delta R$. Properly modeling the optical-elastic interactions, the complicated geometry, and the thermoelastic dynamics of partially phase-transitioned $VO_2$ is beyond the scope of this work. As described in the main text, we approximate the nanostructured film as a periodic surface pillars. The acoustic pulse is modeled as a ‘slab’, or layer, of low density $VO_2$ followed by an identical layer of higher density that travels at a constant velocity as shown in the main text Figure 3A.

As written in the Discussion section of the main text, it is unclear whether the acoustic pulse originates from the $VO_2$-substrate interface or from the top of the $VO_2$ film, so we model both situations using RCWA. For simulations with a downward propagating acoustic wave, the acoustic pulse layers are ‘generated’ from the top surface (i.e. the wave moves out of the top surface at a constant velocity), reflect from the bottom interface, and then are ‘scattered’ at the top surface (perfectly absorbed). For waves traveling upwards, the acoustic pulse layers are generated from the film-substrate interface and are ‘scattered’ at the top surface. During the reflection, if regions of variable density overlap, they coherently add or cancel (we assumed no phase shift upon reflection). The simulations with the pulse launched from the interface more accurately reproduce the chirp in the experimental data.

While these are not accurate models of the pulse generation, scattering, or reflection, we note that these features are not relevant to the conclusions or results of the data. The ‘generation’ of the wave always occurs in the first 9 ps of the simulation, which is not included during the frequency analysis. Furthermore, for the chosen thicknesses, any scattering of the acoustic wave that occurs after 40 ps is also not considered. For the main text analysis and comparison, we also do not consider reflections of acoustic waves, as it is most likely that the acoustic wave is generated from the film-substrate interface and is then scattered at the rough top surface.

The simulation builds a layered model of the grating structure with refractive indices calculated via the CXRO database [15] as function of the photon wavelength, the material composition, and the density. The reflectivity of the grating structure is then computed using RCWA at a specific wavelength using the package RETICOLO [16] in MATLAB [14]. The layers representing the acoustic pulses are translated in time according to the fit velocity from the analytics (see main text Eqs. 1-3). The grating structure is rebuilt, and reflectivity is recalculated for each time step. To compute the change in reflectivity, the resulting reflected intensity values are subtracted and normalized to an identical geometry with the layers representing the acoustic pulses absent. This reflects the experimental data processing procedure described in the methods section of the main text. Therefore, the simulations capture the change in reflectivity only due to a moving density disturbance layer (we do not account for reflectivity changes due to temperature changes, band structure modifications, etc.).

## S3.2 – RCWA Validation in Thin Films

To validate our use of the RCWA model described in SI Section S3.1, we must first show that we can reproduce the Brillouin frequency in a transparent thin film. To do this, we use RCWA to simulate a 1000 nm thick layer of transparent material with a refractive index of $n = 1.5$ on a transparent substrate with $n = 2$. We set the density perturbation to be $\delta\rho = \pm 0.05$ and the acoustic velocity to be $v = 2$ nm/ps. The probe wavelengths ranged 500 nm to 700 nm (visible light), with incidence angles of 0°, 30°, and 56°. We extract the oscillation frequencies in the simulated $\Delta R$ for each probe wavelength and angle, and plot them as a function of the incident light wavevector, as shown in Figure S9. We compare the RCWA results to the frequencies obtained using the analytical expression $f_B = \left(\frac{2v}{\lambda}\right)\sqrt{n^2 - \sin^2\theta}$, where $\lambda$ is the vacuum wavelength, $\theta$ is the incidence angle from normal, $n$ is the refractive index, and $v$ is the longitudinal acoustic velocity. Since this film is transparent to visible light, $n$ only has a real component. We see excellent agreement in this test case, as shown by the strong agreement between the open circles and the solid lines in Figure S9F for each of the simulated angles of incidence. With these results, we can conclude that our simple RCWA model is sufficient to model Brillouin scattering in a transparent film.

As a further validation of our model, we perform a similar RCWA simulation using EUV photon energies that match the EUV-TDBS experiment as the probe, and using the real and the imaginary indices of the $VO_2$ film and the $Al_2O_3$ substrate for a 100 nm thick, uniform film with a downward propagating acoustic wave. The resulting oscillations in the simulated $\Delta R$ are highly damped due to the absorbing nature of $VO_2$ at EUV wavelengths, so we must use the Matrix Pencil Method [17] to accurately extract their frequencies. The comparison of the frequencies extracted from the RCWA simulations to the analytical equation for the Brillouin frequency in absorbing materials (Eq. 3) derived in the main text are shown in Figure 2C. We find that Eq. 3 using the fitted acoustic velocity $v = 2263\ m/s$ shows good agreement with the RCWA results, which lends further credibility to our RCWA simulations.

### S3.3 – Acoustic Pulse Propagation Direction

As discussed in the main text, we use RCWA to simulate the nanostructured film geometry with an upward-propagating acoustic wave that is perfectly absorbed at the top surface. The precise parameters and details are discussed in main text and shown in Figure 3A, and the simulation procedure is the same as described in SI Section S3.1. Because the propagation direction of the acoustic pulse cannot be directly determined from the experimental data, we simulate both possible scenarios for a nanostructured film: an acoustic pulse originating at the substrate interface and propagating upward, and a pulse originating at the top surface and propagating downward.

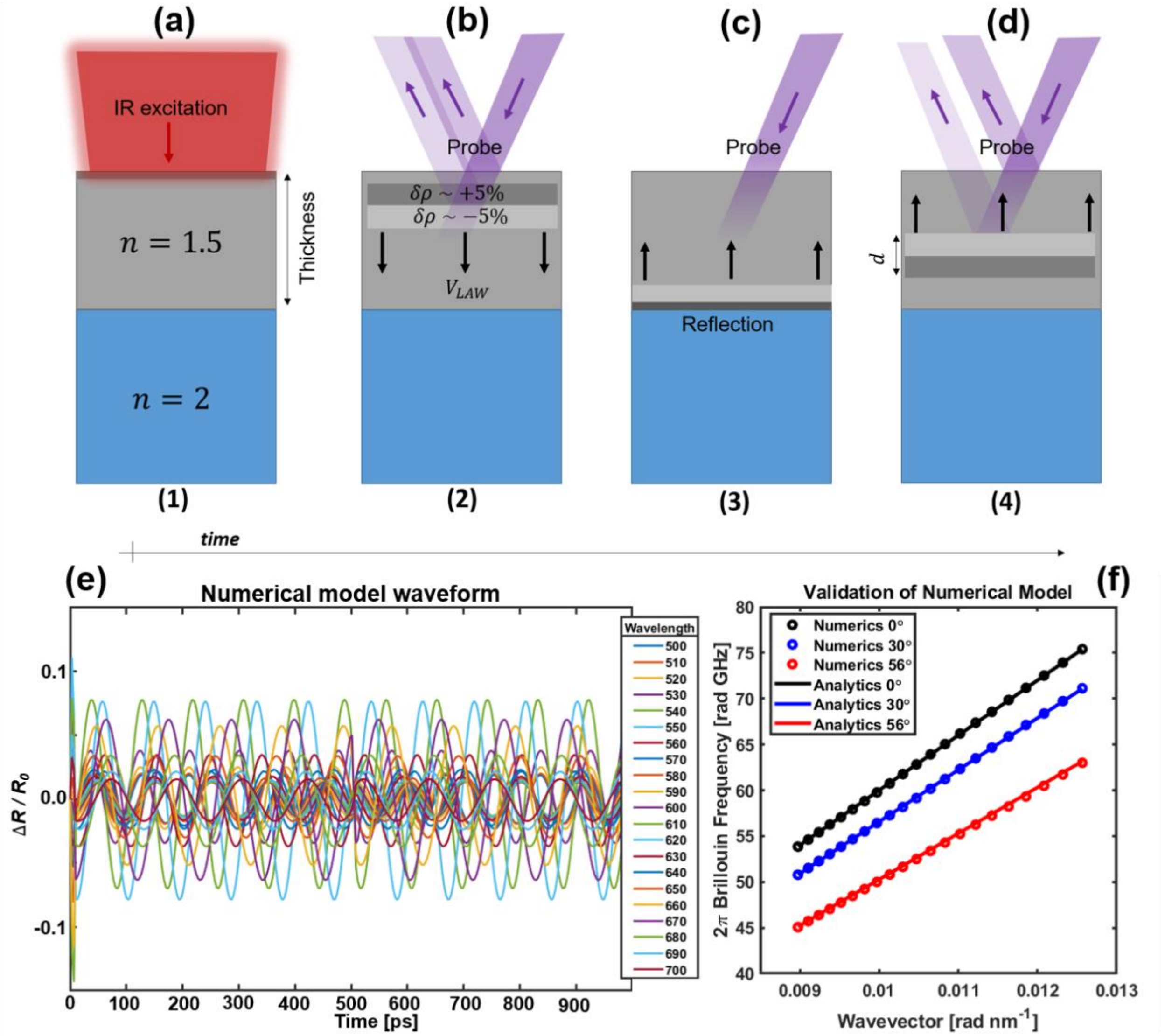

**Figure S9 – RCWA simulation for transparent film.** A-D) Diagram of the generation and propagation of the acoustic pulse in a transparent thin film. E) Simulated change in reflectivity for probe wavelengths from 500 nm to 700 nm (visible light) at an incidence angle of 56°. The oscillation frequency changes as a function of probe wavelength. F) Comparison between RCWA simulations of visible light interaction with propagating acoustic pulse in a transparent film with analytical Brillouin frequencies for three different probe angles of incidence.

Figure S10A shows the simulated transient reflectivity $\Delta R(t)$ for EUV probe energies from 23.9 eV to 46.2 eV, assuming an upward-propagating acoustic pulse. In this geometry, the oscillation frequency decreases with increasing delay time (negative chirp), while the oscillation amplitude increases over time. Figure S10B plots the simulated oscillating reflectivity signals for each probe energy (solid black lines) alongside a sine wave corresponding to the dominant frequency of each trace extracted through CWT (red dashed lines), where the horizontal time axis is defined relative to the temporal occurrence of each peak CWT frequency. Comparing the simulated reflectivities to the extracted dominant frequencies confirms the presence of negative chirp, especially for the intermediate harmonic energies. When compared to the experimental data, the upward-propagating simulation accurately reproduces the negative chirp observed in the experimental Brillouin oscillations, although the simulated increase in amplitude over time does not match the experimental data.

Conversely, Figure S11A shows the simulated $\Delta R(t)$ across the same probe energy range (23.9 eV to 46.2 eV) for a downward-propagating acoustic pulse. Here, the oscillation frequency increases over time (positive chirp), while the oscillation amplitude decreases with delay time. Figure S11B similarly compares the simulated reflectivity traces for each harmonic (solid black lines) against the peak frequency sine wave extracted via CWT (red dashed lines), confirming that the simulated Brillouin oscillations exhibit positive chirp. Consequently, while the downward-propagating pulse simulation captures the decreasing amplitude seen in the experiment, the resulting positive chirp is the exact opposite of the experimental Brillouin frequency behavior.

Because the simulation of a pulse traveling upward (Figure S10) qualitatively reproduces the negative chirp observed in the experimental data, whereas the downward-propagating simulation (Figure S11) exhibits the opposite trend, we conclude that an upward-propagating acoustic pulse is the more physically representative model for our sample. We again emphasize that the use of an upward-propagating acoustic wave in the RCWA simulations is supported by two key pieces of information: (1) the agreement with the negative chirp extracted from the experimental Brillouin oscillations, and (2) the results of the RCWA pump absorbance calculations, which show more absorption near the film-substrate interface than at the surface (see SI Section S3.5 for more details). Potential physical reasons for the discrepancy between the simulated and experimental amplitude trends are discussed in the Discussion section of the main text.

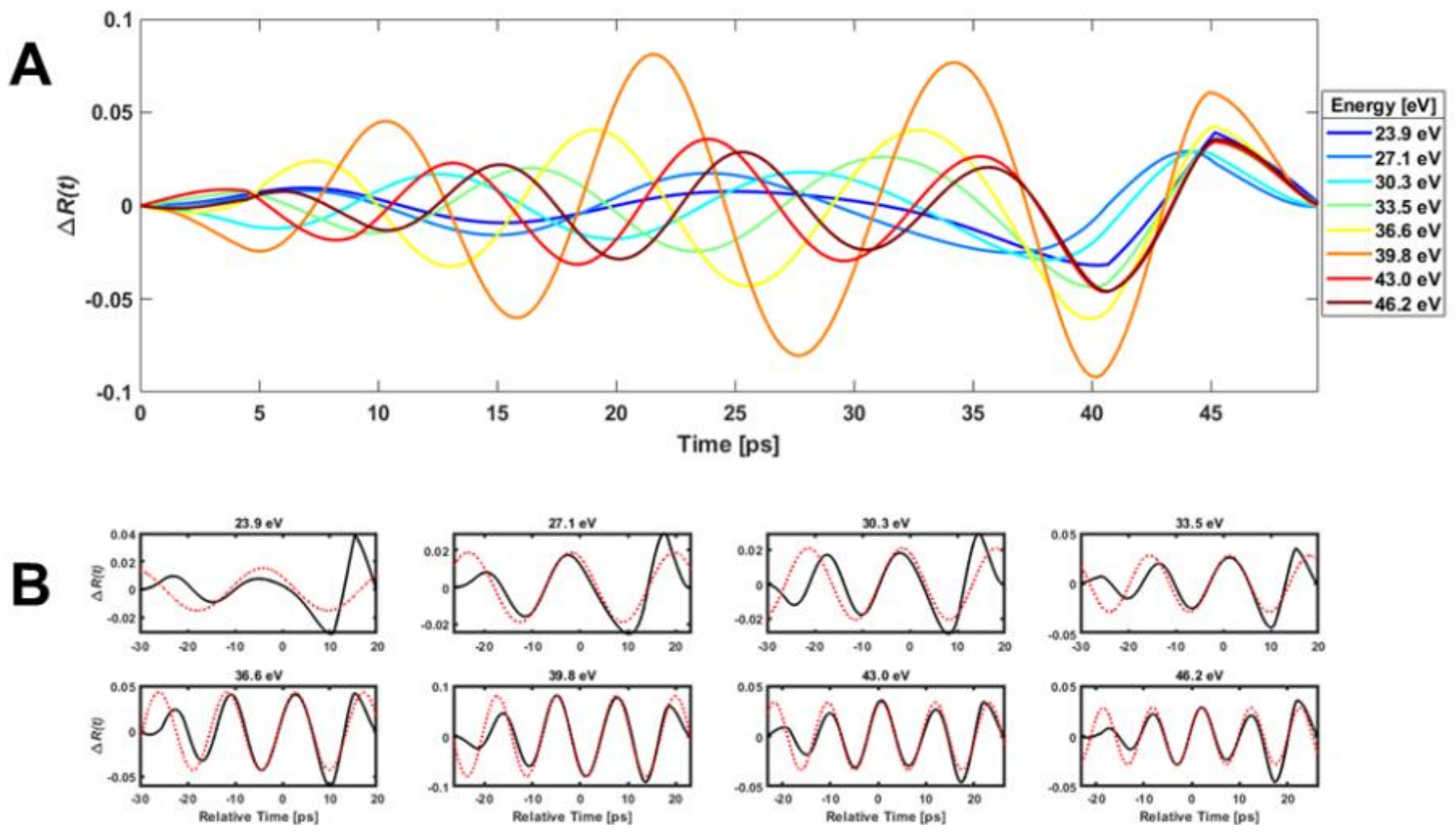

**Figure S10 – RCWA simulation of Brillouin oscillations resulting from an upward-traveling acoustic pulse. (A)** Simulated change in reflectivity across multiple EUV photon energies. Note that the first 9 ps are the generation of the wave and the last 9 ps are the perfect absorption. **(B)** The dominant oscillations extracted via CWT (red dashed

lines) are overlaid on the simulated reflectivity (black solid lines). Relative time is defined as the delay-time relative to the occurrence of the dominant frequency extracted by CWT. For intermediate photon energies, we observe that the extracted frequency decreases slightly as delay time increases (negative chirp), which qualitatively matches experimental observations.

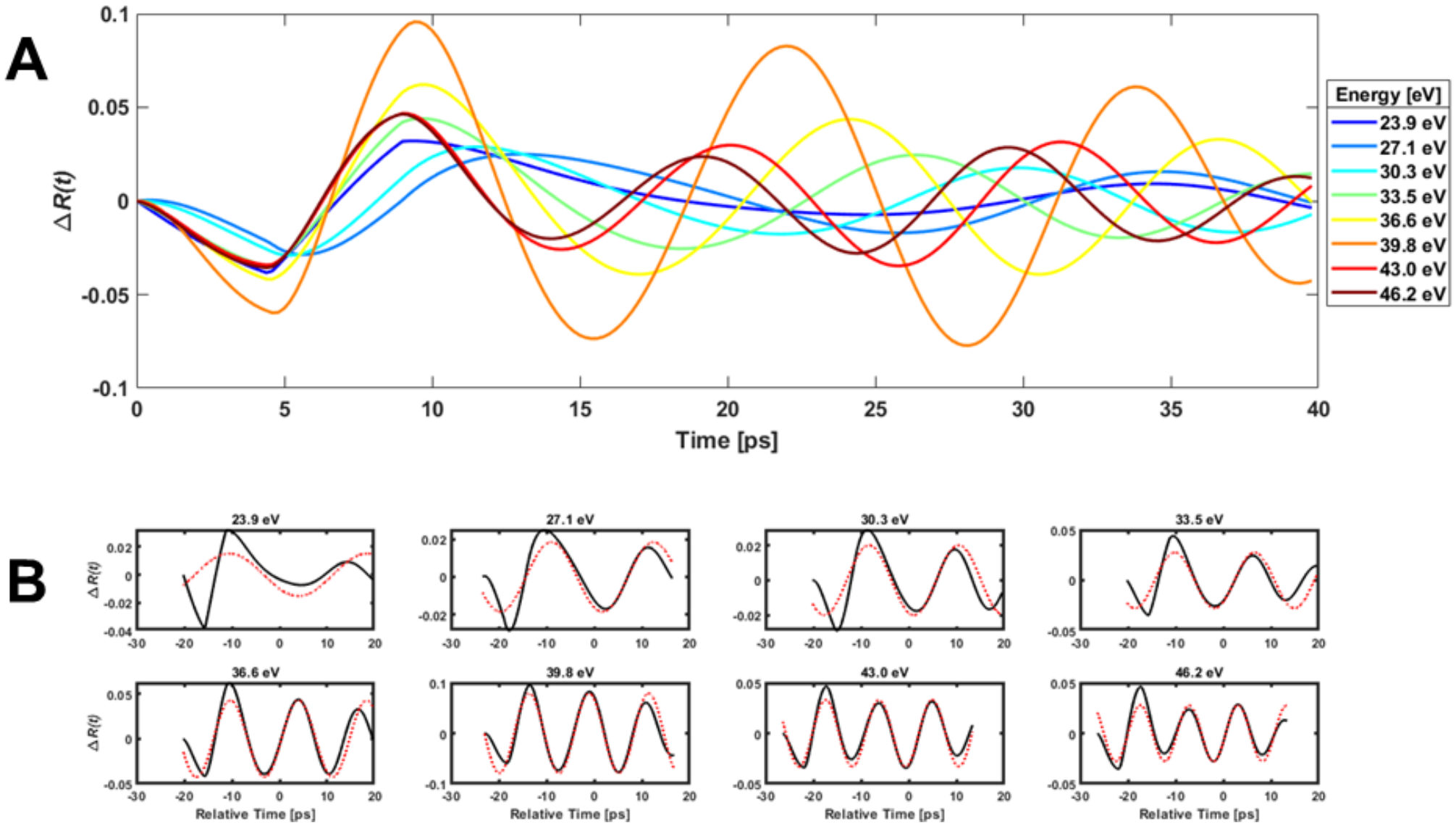

**Figure S11 – RCWA simulation of Brillouin oscillations resulting from a downward-traveling acoustic pulse.** **(A)** Simulated change in reflectivity across multiple EUV photon energies. The first 9 ps are the generation of the wave and the simulation is terminated at 40 ps. **(B)** The dominant oscillations extracted via CWT (red dashed lines) are overlaid on the simulated reflectivity (black solid lines). Relative time is defined as the delay-time relative to the occurrence of the dominant frequency extracted by CWT. For intermediate photon energies, we observe that the extracted frequency increases slightly as delay time increases (positive chirp). This is the inverse of the trend in the experimental data, and the opposite behavior to the simulation of the upward traveling acoustic pulse.

## S3.4 – RCWA Simulation Sensitivity to Various Parameters

Since the RCWA simulations use a simplified periodic model to approximate the nanostructured $VO_2$ film, we evaluated several model parameters to verify that varying specific geometric features does not change the qualitative agreement to the experimental data. Specifically, we examined the sensitivity of the simulated reflectivity signal to the presence of the $VO_2$-substrate interface, as well as the duty cycle and period of the surface structures.

### *VO2-Substrate Interface*

To assess how the presence of the substrate interface modifies the simulated $\Delta R(t)$, we modeled four distinct sample configurations (shown schematically in the cartoons in Figure S12): nanoscale $VO_2$ pillars in vacuum (no substrate), $VO_2$ pillars on a $VO_2$ substrate, $VO_2$ pillars on a sapphire substrate, and $VO_2$ pillars atop a 2 nm continuous $VO_2$ thin film layer on a sapphire substrate.

As shown in Figure S12, the three geometries that include a $VO_2$-substrate interface yield similar oscillation frequencies in their transient reflectivity signals and only exhibit minor differences in amplitude. In contrast, the $VO_2$ pillars in vacuum display a markedly different amplitude profile. This comparison demonstrates that the presence of an interface impacts the observed reflectivity signal characteristics more than the exact composition of the substrate.

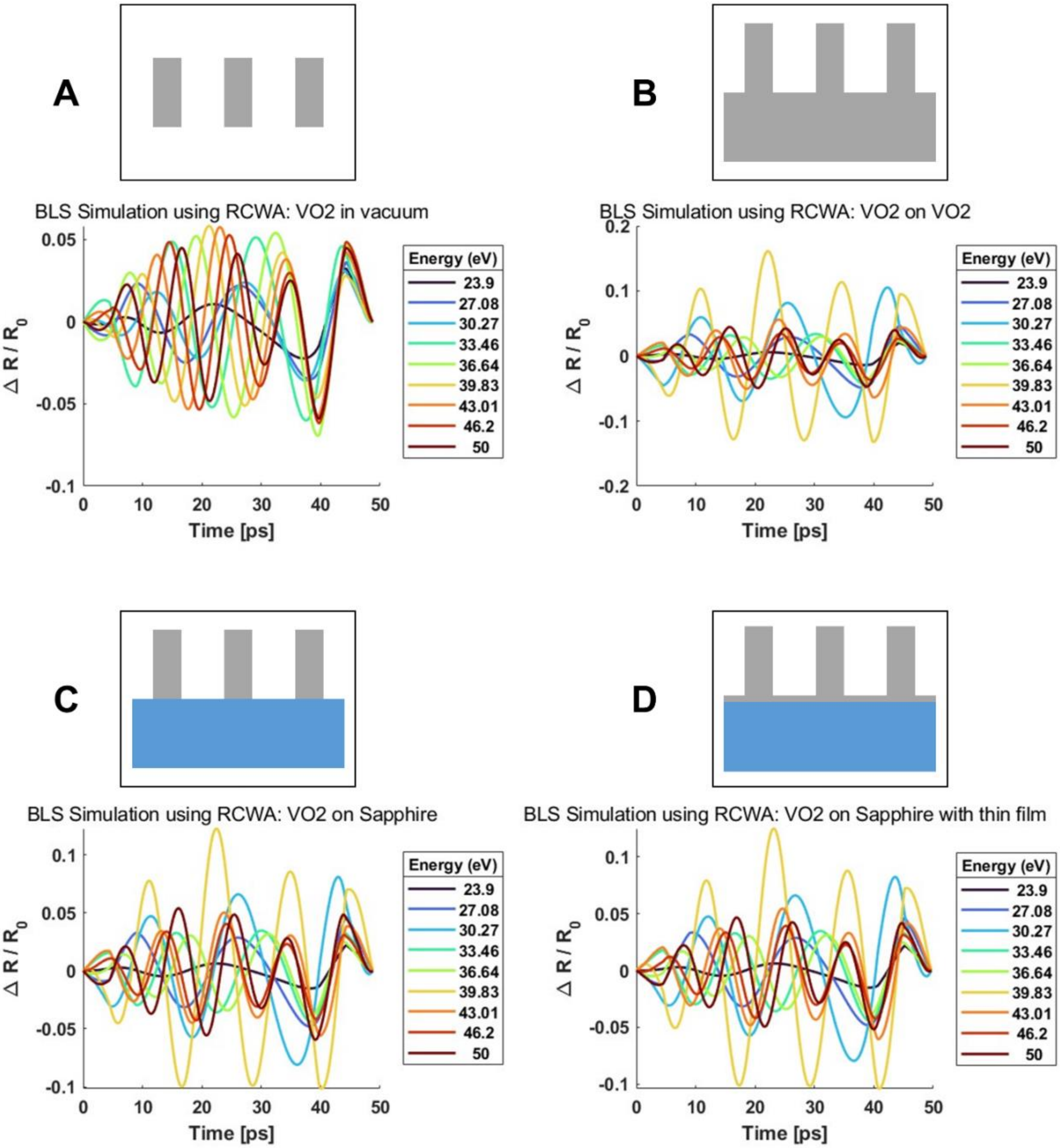

**Figure S12 – Interface sensitivity of the acoustic wave.** Simulated transient reflectivity for $VO_2$ nanopillars in four

configurations: **(A)** in vacuum, **(B)** on a bulk $VO_2$ substrate, **(C)** on a sapphire substrate, and **(D)** on a 2 nm $VO_2$ thin film layer on a sapphire substrate. The distinct amplitude characteristics of the vacuum simulation indicate that the experimental signal is strongly influenced by the presence of a substrate beneath the $VO_2$ pillars.

### *Nanostructure Period, Duty Cycle, and Height*

Next, we modeled the effect of varying nano-pillar period ($P$), duty cycle ($\eta = L/P$), and height on the simulated reflectivity signals. For these sensitivity tests, we used the fourth interface geometry described above ($VO_2$ pillars atop a 2 nm continuous $VO_2$ thin film layer on a sapphire substrate, shown in Fig. S12D). This configuration was selected because electrical hysteresis and STEM measurements confirm that our physical sample is continuous across the substrate rather than consisting of isolated islands (see SI Section 1.3).

We simulated the EUV reflected intensity at each probe energy while varying the pillar period, duty cycle, and height. For each parameter set, we applied CWT analysis to extract the dominant oscillation frequency of the simulated reflectivity signals. These simulations span a broad parameter space, yielding complex variations in Brillouin oscillation amplitude, frequency, and temporal chirp, a full analysis of which is beyond the scope of this work. Nevertheless, we identify several key trends across the varied nanostructure dimensions. Most notably, pronounced Brillouin oscillations are present in the simulated reflectivity signals across all probe energies, regardless of the specific size and spacing of the nanostructures. Furthermore, for any given set of structural parameters (e.g. duty cycle, period, height), the extracted oscillation frequencies for the simulated reflectivities reproduced the main trend observed in the experimental data—increasing oscillation frequency with higher EUV photon energy, consistent with Brillouin scattering. Because the Brillouin oscillations persist across our entire simulated parameter space, rather than requiring a finely tuned specific geometry, we conclude that the nanostructured surface enables prolonged, enhanced Brillouin oscillations in our simulations. As noted in the main text, these results support our finding that nanostructured surfaces can facilitate subsurface EUV measurements in otherwise opaque media.

Examining the individual structural parameters, the simulation results indicate that as the duty cycle increases, the oscillation frequency decreases. This trend is shown in the main text Figure 3B and is generally consistent across simulated probe energies. In contrast, varying the nano-pillar period produces little change in the dominant Brillouin oscillation frequency for a given probe energy. Similarly, when varying the simulated height of the nano-pillars, we consistently see the presence of Brillouin oscillations, and do not observe significant shifts in the dominant frequencies.

We note that these overall trends—consistent Brillouin oscillations across different geometries, decreasing frequency at larger duty cycles, and minimal sensitivity to pillar period or height—begin to break down at lower EUV energies. In the simulated reflectivities for probe energies of 27.1 eV and 23.9 eV, there is significantly more variability in the extracted oscillation frequencies when changing the pillar height, duty cycle, or period. This variability may indicate a stronger sensitivity to the specific nanostructure dimensions at lower probe energies, or may stem from uncertainties in the optical constants below 30 eV, where experimentally measured refractive indices are not available and were instead linearly extrapolated [15]. To verify that the observed variability is not solely an artifact of the extrapolation of the indices of refraction, we also replaced the refractive indices of $VO_2$ film below 30 eV with the tabulated $n$ value at 50 eV. Comparing the frequencies from this simulation to those extracted from the simulations with extrapolated indices, we found that the variability in the Brillouin oscillations as a function of geometry at the lower probe energies (27.1 eV and 23.9 eV) was similar.

In conclusion, we find that for variations in nanopillar period, duty cycle, and height that reflect the complexity of the $VO_2$ thin film, the simulated Brillouin frequencies consistently increase with increasing EUV photon energy (shown in Figure 2C for the RCWA model geometry described in the main text). This overall trend persists even at lower EUV photon energies, where some variability in the extracted oscillation frequency is observed. These model sensitivity analyses support our conclusion that long-lived, pronounced Brillouin oscillations in an absorbing medium are a consequence of surface nanostructuring, rather than an artifact of a specific model geometry.

## S3.5 – Absorption Calculations

We used RCWA to model the absorption of the pump pulse within $VO_2$ nanostructures of different shapes [16]. We again simulate multiple potential nanostructure shapes to reflect the complicated surface profile of our sample. The experiment is designed to pump with approximately 800 nm TE-polarized light at an incidence angle of 55.5° (see main text Methods section). Using these parameters, we simulate the resulting electric field distribution across a range of $VO_2$ geometries.

Since the light is TE-polarized, the local absorption loss is then calculated as

$$\text{Loss} = \frac{\pi}{\lambda} \text{Im}[\epsilon] \left| E_y \right|^2,$$

where $\epsilon$ is the relative permittivity, $\lambda$ is the wavelength, and $E_y$ is the TE-polarized electric field [16]. The absorption is then visualized by plotting both a 2D spatial absorption map, shown by the redder areas of the plots in Figure S13A for a pyramid feature, a sine wave feature, and a rectangular feature. Figure S13B shows the absorption in the center of each nanostructure ($x = 0$) as a function of the z-position, where $z = 0$ defined as the interface between the $VO_2$ nanostructured film and the sapphire substrate. For all three geometries, these results show preferential absorption localized near the bottom of the nanostructures, as the absorption density lines trend downwards as the z-position increases in Figure S13B.

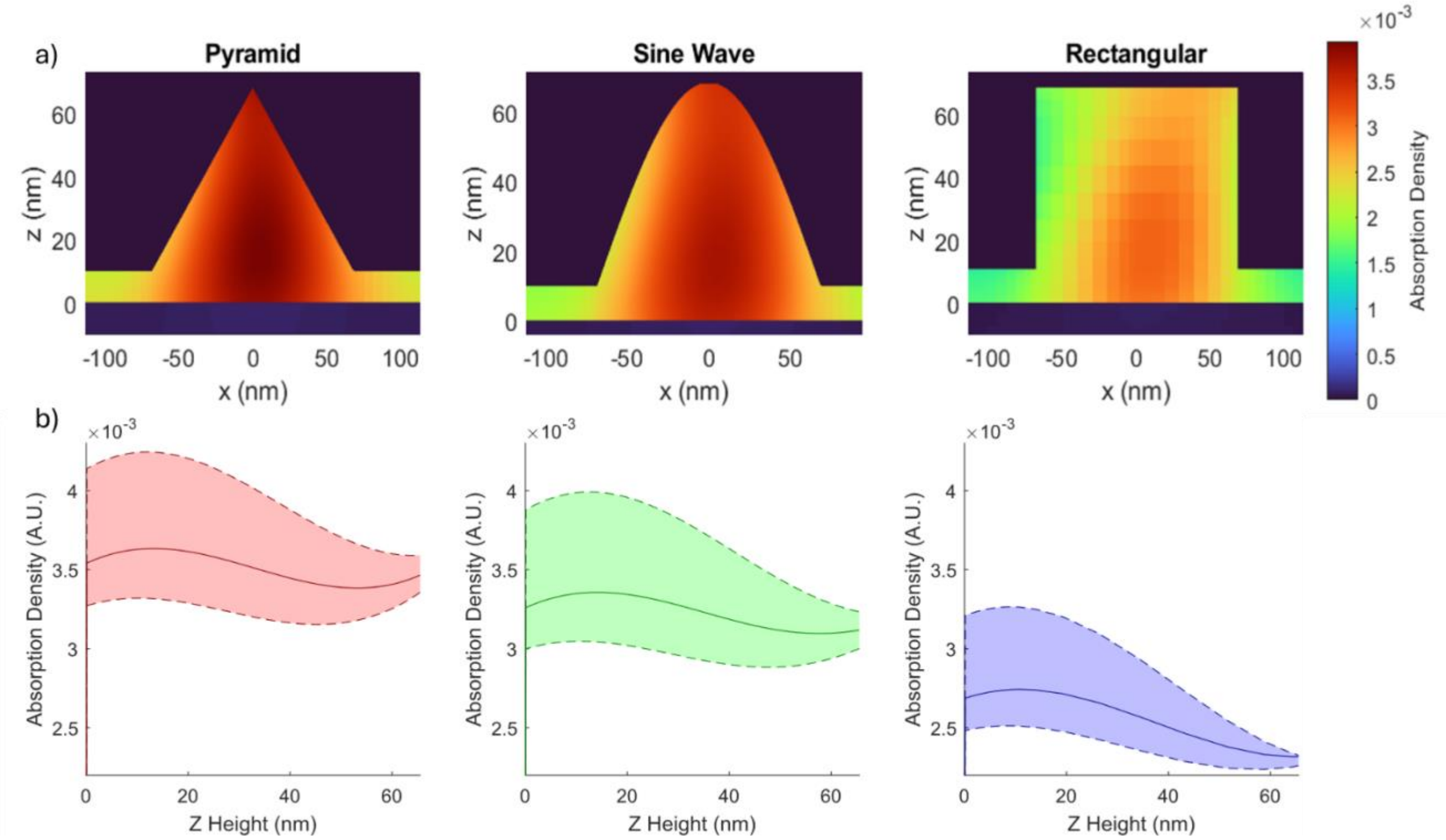

**Figure S13 – Absorption calculations.** **(A)** Absorption maps generated from RCWA-simulated electric fields across three different $VO_2$ nanostructure geometries with dimensions comparable to the AFM-measured features, under 800 nm TE-polarized light at 55.5° incidence. **(B)** Center-line profiles corresponding to the absorption maps in (a), with shaded regions indicating the uncertainty arising from the range of linewidths measured by AFM.

## References

[1] D. Nečas and P. Klapetek, “Gwyddion: an open-source software for SPM data analysis,” *Open Phys.*, vol. 10, no. 1, pp. 181–188, Feb. 2012, doi: 10.2478/s11534-011-0096-2.

[2] L. Vincent and P. Soille, “Watersheds in digital spaces: an efficient algorithm based on immersion simulations,” *IEEE Trans. Pattern Anal. Mach. Intell.*, vol. 13, no. 6, pp. 583–598, Jun. 1991, doi: 10.1109/34.87344.

[3] S. Bhupathi *et al.*, “Femtosecond Laser-Induced Vanadium Oxide Metamaterial Nanostructures and the Study of Optical Response by Experiments and Numerical Simulations,” *ACS Appl. Mater. Interfaces*, vol. 12, no. 37, pp. 41905–41918, Sep. 2020, doi: 10.1021/acsami.0c03844.

[4] J. Yoon, W.-K. Hong, Y. Kim, and S.-Y. Park, “Nanostructured Vanadium Dioxide Materials for Optical Sensing Applications,” *Sensors*, vol. 23, no. 15, p. 6715, Jul. 2023, doi: 10.3390/s23156715.

[5] F. Dumas-Bouchiat, M. Gaudin, I. A. Alonzo Zapata, and C. Champeaux, “VO2 thin films: various microstructures for hysteresis manipulations,” *Vacuum*, vol. 227, p. 113408, Sep. 2024, doi: 10.1016/j.vacuum.2024.113408.

[6] T. Chang, L. Wang, C. Yang, and X. Cao, “Strain-Free Vanadium Dioxide Films with Stable Phase-Transition Temperatures for Flexible Phase Change Devices,” *ACS Appl. Nano Mater.*, vol. 7, no. 11, pp. 12445–12451, Jun. 2024, doi: 10.1021/acsanm.4c00789.

[7] S. Lysenko, V. Vikhnin, A. Rúa, F. Fernández, and H. Liu, “Critical behavior and size effects in light-induced transition of nanostructured $VO_2$ films,” *Phys Rev B*, vol. 82, no. 20, p. 205425, Nov. 2010, doi: 10.1103/PhysRevB.82.205425.

[8] S. Lysenko, A. Rua, F. Fernandez, and H. Liu, “Optical nonlinearity and structural dynamics of VO2 films,” *J. Appl. Phys.*, vol. 105, no. 4, p. 043502, Feb. 2009, doi: 10.1063/1.3078141.

[9] S. Lee *et al.*, “Anomalously low electronic thermal conductivity in metallic vanadium dioxide,” *Science*, vol. 355, no. 6323, pp. 371–374, Jan. 2017, doi: 10.1126/science.aag0410.

[10] H. Liu *et al.*, “Laser excitation and excited state dynamics in vanadium dioxide thin film,” *J. Lumin.*, vol. 119–120, pp. 404–411, Jul. 2006, doi: 10.1016/j.jlumin.2006.01.025.

[11] J. A. Hofer *et al.*, “Ultrathin VO2 Films on Functional Substrates,” *ACS Appl. Mater. Interfaces*, vol. 17, no. 15, pp. 22992–23002, Apr. 2025, doi: 10.1021/acsami.5c02682.

[12] J. Y. Suh, R. Lopez, L. C. Feldman, and R. F. Haglund Jr., “Semiconductor to metal phase transition in the nucleation and growth of VO2 nanoparticles and thin films,” *J. Appl. Phys.*, vol. 96, no. 2, pp. 1209–1213, Jul. 2004, doi: 10.1063/1.1762995.

[13] J. M. Lilly, *jLab: A data analysis package for MATLAB*. (2016). MATLAB. [Online]. Available: https://jmlilly.net/code

[14] The Mathworks Inc., *Matlab*. (2019). [Online]. Available: https://www.mathworks.com

[15] B. L. Henke, E. M. Gullikson, and J. C. Davis, “X-Ray Interactions: Photoabsorption, Scattering, Transmission, and Reflection at $E$ = 50-30,000 eV, $Z$ = 1-92,” *At. Data Nucl. Data Tables*, vol. 54, no. 2, pp. 181–342, Jul. 1993, doi: 10.1006/adnd.1993.1013.

[16] J. P. Hugonin and P. Lalanne, “RETICOLO software for grating analysis.” 2025. [Online]. Available: https://arxiv.org/abs/2101.00901

[17] A. Beardo *et al.*, “A General and Predictive Understanding of Thermal Transport from 1D- and 2D-Confined Nanostructures: Theory and Experiment,” *ACS Nano*, vol. 15, no. 8, pp. 13019–13030, Aug. 2021, doi: 10.1021/acsnano.1c01946.